\PassOptionsToPackage{hyphens}{url}\documentclass[paper]{JFM-FLM_Au}
\usepackage{amsmath}
\usepackage{array,tabularx}
\usepackage{xcolor}
\newcommand{\Us}{U_\mathrm{s}}

\lefttitle{M. Jadidi}
\righttitle{Origin and growth of inertial drag}
\title{The origin and growth of inertial drag in porous media}
\author{Mohammad Jadidi\aff{1}}
\affiliation{\aff{1}School of Civil, Aerospace and Design Engineering, University of Bristol, Bristol BS8 1TR, UK}
\corresau{Mohammad Jadidi, \email{m.jadidi@bristol.ac.uk}}
\ExplSyntaxOn\cs_generate_variant:Nn\str_replace_all:Nnn{Nnx}
\NewDocumentCommand{\refdoi}{m}{\group_begin:\str_set:Nn\l_tmpa_str{#1}
  \str_replace_all:Nnx\l_tmpa_str{<}{\c_percent_str 3C}\str_replace_all:Nnx\l_tmpa_str{>}{\c_percent_str 3E}
  \str_set:Nx\l_tmpa_str{https://doi.org/\str_use:N\l_tmpa_str}\str_set:Nn\l_tmpb_str{#1}
  \use:c{hyper@linkurl}{doi:\str_map_inline:Nn\l_tmpb_str{\str_case:nnF{##1}{{<}{\textless}{>}{\textgreater}{/}{/\allowbreak}{-}{-\allowbreak}{_}{\textunderscore}}{##1}}}{\l_tmpa_str}\group_end:}
\ExplSyntaxOff
\def\email#1{\href{mailto:#1}{#1}}%
\hypersetup{linkcolor=blue}
\makeatletter
\def\jfmpagenum{{\cppagefont\thepage}}
\def\ps@headings{\let\@mkboth\markboth
  \def\@oddhead{\hfill{\itshape\@righttitle}\hfill}\def\@evenhead{\hfill{\itshape\@lefttitle}\hfill}%
  \def\@oddfoot{\hbox to \textwidth{\hfill\jfmpagenum}}\def\@evenfoot{\hbox to \textwidth{\jfmpagenum\hfill}}%
  \def\sectionmark##1{\markboth{##1}{}}\def\subsectionmark##1{\markright{##1}}}
\def\ps@titlepage{\leftskip\z@\let\@mkboth\@gobbletwo\vfuzz=5\p@
  \def\@oddhead{}\def\@evenhead{}\def\@oddfoot{\hbox to \textwidth{\hfill\jfmpagenum}}\def\@evenfoot{\@oddfoot}%
  \def\sectionmark##1{}\def\subsectionmark##1{}}
\def\@maketitle{\newpage\vspace*{10\p@}%
 {\flushleft{\titlefont\@title\par}\vspace*{23.5\p@}%
  {\normalfont\authorfont\fontswitch\bfseries\baselineskip=12\p@\lowercase{\@author}\par}\vspace*{2\p@}%
  {\normalfont\small\@affiliation\par\vspace*{2pt}}%
  \ifx\@corresau\empty\else{\normalfont\small\@corresau\par}\fi}}
\makeatother
\begin{document}
\maketitle
\begin{abstract}
Inertia raises the pressure drop across a porous medium above the value given by Darcy's law. This inertial drag is described by correlations with constants fitted to each medium. It remains uncertain where in the pores it arises, and whether it can be predicted without an inertial simulation or experiment. Both questions are examined with 4025 lattice-Boltzmann simulations of 17 classic and random media and six lattices based on triply periodic minimal surfaces. Three lattices are tortuous, with winding channels, and three are pore--throat lattices, with wide chambers joined by narrow throats. An exact relation, known for ducts, shows that the inertial drag is the viscous dissipation of the departure of the mean flow from the Stokes flow and of the fluctuations. This dissipation is distributed along the channels in tortuous lattices but concentrated near the throats in pore--throat lattices. At weak inertia, the relation predicts the drag from two creeping-flow solutions with a median error of 3\,\%. A new correlation developed in this study, the two-number drag law, extends the prediction to strong inertia. Its two numbers are the onset coefficient and the share of the pore space with a straight path along the flow. For media outside its fit, with the onset taken from slow-flow simulations, the median error is 10\,\%, compared with 47\,\% for the Ergun law. For lattices, it is 11\,\% from creeping flow and geometry alone. Against two experiments on printed lattices, the error is 14 to 33\,\%.
\end{abstract}

\section{Introduction}\label{sec:intro}

Slow flow through a porous medium obeys Darcy's law, in which the permeability is the only property of the medium \citep{Whitaker1986}. Once inertia matters, the pressure drop rises above this law, and the rise is commonly described by a Forchheimer correction whose coefficient must be fitted to data for each medium \citep{Whitaker1996,Lasseux2011}. The packed-bed laws of \citet{Ergun1952} and \citet{Macdonald1979} give this coefficient for beds of grains, but for other media they can be wrong by a large factor, and nothing in their form explains why. A constant coefficient can also fail \citep{BalhoffWheeler2009,Lasseux2011,Kim2026}, and its fitted value depends on the range of Reynolds numbers used in the fit \citep{Gan2025}. The present work asks where in the pores inertial drag arises, and whether it can be predicted before any inertial flow is computed or measured.

At weak inertia, the extra drag of a periodic medium grows with the square of the Reynolds number \citep{MeiAuriault1991,Firdaouss1997}, and its coefficient follows from linear problems posed on the Stokes flow \citep{MeiAuriault1991,SkjetneAuriault1999}. Such problems have been solved for a wavy duct, arrays of cylinders and a few images of rock \citep{BalhoffMikelic2010,To2016,Pauthenet2018}. Simulations of random grains show that the onset of inertia depends on the shape and disorder of the grains \citep{ZhangJ2024}\ and on the measure used to detect it \citep{Sniezek2024}.

At strong inertia, the drag of ordered media depends on the jets and wakes at their throats \citep{KochLadd1997,HillKochLadd2001a,HillKochLadd2001b}, and the flow can become unsteady at a Reynolds number that depends on the size of the simulated domain \citep{Agnaou2016}. In two-dimensional arrays, the drag has been linked to the curvature of the streamlines and to the change of kinetic energy along them \citep{Agnaou2017}. Laws that span all regimes exist, but they fit two or three constants to each medium \citep{Sivanesapillai2014,Arthur2024,SinghSharifabad2026}. A network of model ducts can predict the drag of sphere packs and sandstones without an inertial simulation of the medium itself \citep{BalhoffWheeler2009}, although it does not give one law for all media. Two gaps remain. To our knowledge, there is no exact statement of which part of the pore flow carries the extra drag of a porous medium. There is also no single law with a few numbers of the pore space that carries over from one three-dimensional medium to another without inertial data.

Triply periodic minimal surface (TPMS) lattices are well suited to closing these gaps. A TPMS is a smooth surface of zero mean curvature that repeats in three directions and divides space into two interwoven labyrinths \citep{Schoen2012,HanChe2018}. Filling one labyrinth with solid gives a porous network in which a formula sets every channel and throat \citep{AlKetan2019}. Topology, porosity and cell shape can thus be changed one at a time, which is not possible in a natural medium. The lattices are also of practical interest, because additive manufacturing builds them with cells of a few millimetres \citep{Feng2022}. They are proposed for heat exchangers \citep{Iyer2022,Dixit2022}, chemical microreactors \citep{Feng2022}, membranes \citep{Femmer2015}, bone scaffolds \citep{Kapfer2011}\ and sound absorbers \citep{Yang2020}, and many of these devices operate at Reynolds numbers at which inertia controls the pressure drop.

For cubic cells, the creeping-flow permeability is reasonably well mapped \citep{JungTorquato2005,Gajetti2025,Savoldi2026}. Darcy--Forchheimer coefficients exist for four families at low porosity \citep{Rathore2022}, and friction factors for stretched sheets of two families \citep{Ibhadode2024}. \citet{AhmedBottaro2023} simulated sheets of six families, five of them the same as here, and showed that inertia lowers their effective permeability. The pressure drop has been measured in printed Diamonds \citep{Hawken2023} and in three other lattices \citep{Kim2026}. None of these studies shows where in the pores the extra drag arises, or predicts it for a family without inertial data.

The present work follows the inertial drag of six TPMS networks, the Gyroid, Diamond, Fischer--Koch~S, Primitive, I-WP and Neovius, from its onset to a cell Reynolds number of about 2000. The cells are periodic, so that the computed drag belongs to the medium alone. In a porous block of finite size, by contrast, part of the flow leaves through the permeable side \citep{Jadidi2022}, and the pressure drag depends on how much of the channel the block fills \citep{JadidiBed2023}. The work proceeds in three steps. The first step locates the extra drag. An exact relation, known for periodic ducts \citep{Fukagata2009}, is applied to the porous cell and shows that the extra drag is the viscous dissipation of two flows, the departure of the mean flow from the Stokes flow and the fluctuations. Both contributions are mapped in the pores. The second step obtains the onset of inertia from the same relation and two creeping-flow solutions, which are computed here for 282 lattices. The third step addresses the growth of the drag at strong inertia, for which a scaling argument shows that it depends on the share of the pore space that offers a straight path along the flow.

The three steps lead to a new correlation with two numbers of the pore space, called the two-number drag law. It is tested on 1130 simulations of lattices, sphere arrays, packs, foams and fibre mats, each predicted with constants fitted without the family or medium concerned. A further test uses 342 pressure drops measured in printed lattices by \citet{Kim2026} and \citet{Hawken2023}. The contributions of this work are the application of the exact relation to porous media, with the resulting maps of the extra drag, and the law itself.

Section~\ref{sec:geometry} describes the lattices, the comparison media and the simulations. Section~\ref{sec:where} derives and tests the exact relation and maps the extra drag. Section~\ref{sec:onset} predicts the onset of inertia, and \S\,\ref{sec:held} describes how the drag of the six networks grows. Section~\ref{sec:twonumber} derives and tests the two-number drag law, and \S\,\ref{sec:conclusions} summarises the findings.
\section{Lattices, comparison media and simulations}\label{sec:geometry}

\subsection{Minimal surfaces as porous networks}\label{sec:tpms}

\begin{figure}
\centering
\includegraphics[width=0.92\textwidth]{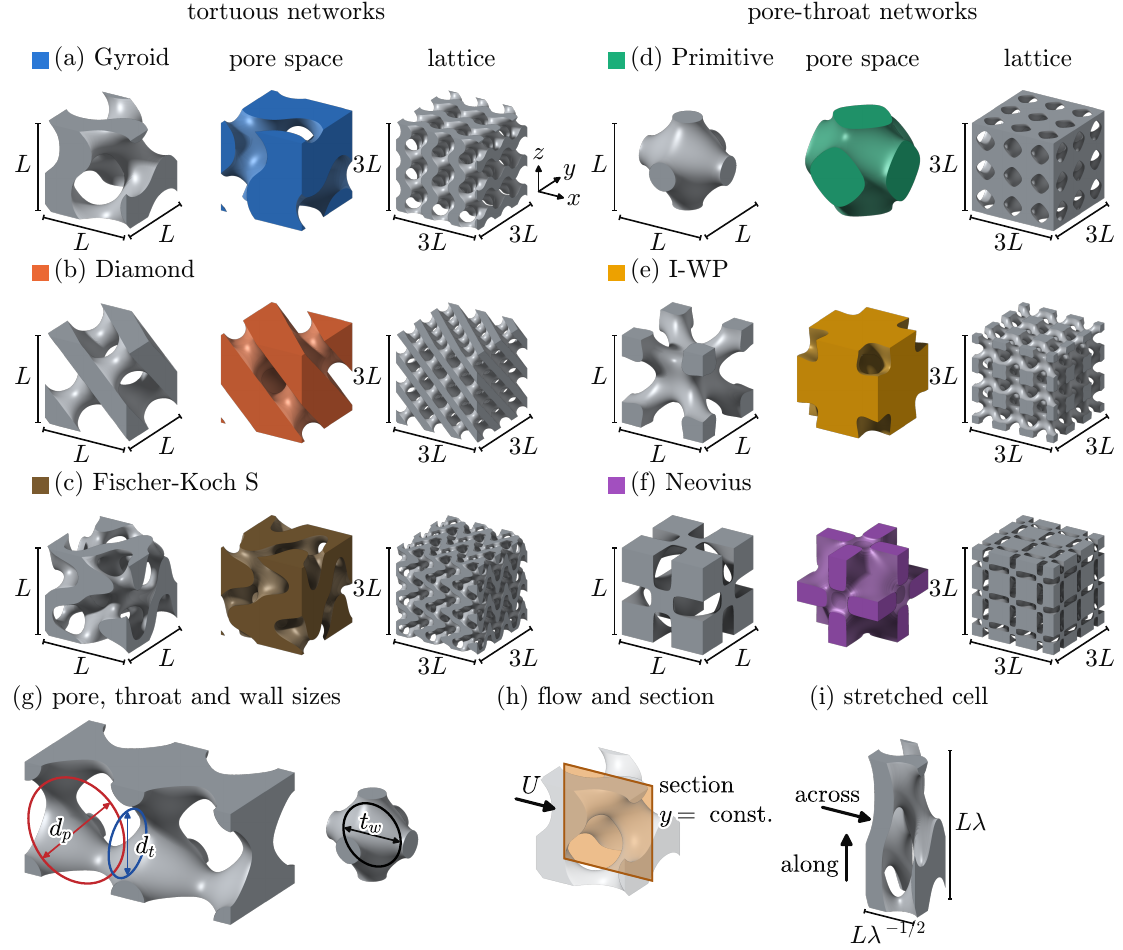}
\caption{Geometry of the six network TPMS lattices at porosity $\varepsilon=0.65$, and the terms used in this paper. (a--f) For each family, the solid in one cubic cell of edge $L$, the pore space of the same cell in the colour that marks the family in all later figures, and the solid of $3\times3\times3$ cells. In (d) the solid cell is centred on a node of the solid, and the pore space and the lattice are centred on a pore. The axes $x$, $y$ and $z$ lie along the cell edges and keep this orientation in every figure unless stated. (g) The three lengths on the Primitive. The pore diameter $d_p$ (red) is that of the largest sphere in the pore space, the throat diameter $d_t$ (blue) that of the largest sphere that can pass along an axis, and the wall thickness $t_w$ (black) that of the largest sphere in the solid. The front face is a cut through the pore centres. (h) The mean flow $U$ and a section of constant $y$, the plane in which most fields are shown. (i) A cell stretched by $\lambda=2$ along $z$, with the directions along and across the stretch. All surfaces are drawn from the exact equation (\ref{eq:levelsets}).}%
\label{fig:families}
\end{figure}

A minimal surface has zero mean curvature at every point, so that each small patch is a saddle whose two principal curvatures cancel \citep{HanChe2018}. When such a surface repeats in three directions without intersecting itself, it divides space into two labyrinths that interpenetrate everywhere, never meet and are each connected in all three directions \citep{Schoen2012}. Short Fourier series give close approximations of these surfaces as their zero sets \citep{vonSchnering1991,Gandy2001}. With $\boldsymbol{\xi} = 2\pi(x/L_x,\,y/L_y,\,z/L_z)$ the coordinates scaled by the cell lengths, the six surfaces studied here are
\begin{equation}
\begin{aligned}
\phi_\mathrm{G} &= \sin\xi\cos\eta + \sin\eta\cos\zeta + \sin\zeta\cos\xi,\\
\phi_\mathrm{D} &= \sin\xi\sin\eta\sin\zeta + \sin\xi\cos\eta\cos\zeta + \cos\xi\sin\eta\cos\zeta + \cos\xi\cos\eta\sin\zeta,\\
\phi_\mathrm{P} &= \cos\xi + \cos\eta + \cos\zeta,\\
\phi_\mathrm{I} &= 2(\cos\xi\cos\eta + \cos\eta\cos\zeta + \cos\zeta\cos\xi) - (\cos2\xi + \cos2\eta + \cos2\zeta),\\
\phi_\mathrm{V} &= 3(\cos\xi + \cos\eta + \cos\zeta) + 4\cos\xi\cos\eta\cos\zeta,\\
\phi_\mathrm{S} &= \cos2\xi\sin\eta\cos\zeta + \cos\xi\cos2\eta\sin\zeta + \sin\xi\cos\eta\cos2\zeta,
\end{aligned}
\label{eq:levelsets}
\end{equation}
for the Gyroid (G), Diamond (D), Primitive (P), I-WP (I), Neovius (V) and Fischer--Koch~S (S) surfaces \citep{Wohlgemuth2001,AlKetan2019}. The lattices considered here are made by filling one labyrinth with solid. The solid is the region $\phi \ge c$ and the pore space is the region $\phi < c$, which gives a single connected network of channels around a connected solid skeleton (figure~\ref{fig:families}).

The symmetry of each surface determines how its channels run. The Gyroid channels are helices around the three cell axes. The Gyroid has no mirror plane, so its two labyrinths are mirror images of each other, and a network built from one of them is chiral \citep{Schoen2012,Saranathan2010}. The Diamond channels also wind, but along zigzag paths joined at tetrahedral nodes, and the network has no handedness because it contains centres of inversion \citep{HanChe2018}. The Fischer--Koch~S surface has no mirror plane normal to a cell axis either. Its channels wind on a finer scale than those of the Diamond, and several of them cross each cell (figure~\ref{fig:families}).

The Primitive, I-WP and Neovius surfaces are sums of cosines, so that the planes normal to each axis through the centre and the faces of the cell are mirror planes. Their channels run straight along the axes and alternate between wide chambers at the nodes and narrow throats between them. In the Neovius, the throats shrink to short necks between almost closed chambers (figure~\ref{fig:families}). The six families thus form two groups. The Gyroid, Diamond and Fischer--Koch~S are tortuous networks, in which the pore channels change direction in every cell. The Primitive, I-WP and Neovius are pore--throat networks, in which wide pores, here called chambers, are joined by narrow throats. This difference between tortuous and straight channels underlies most of the results below.

\subsection{Porosity and stretch}\label{sec:porosity-stretch}

\begin{figure}
\centering
\includegraphics[width=\textwidth]{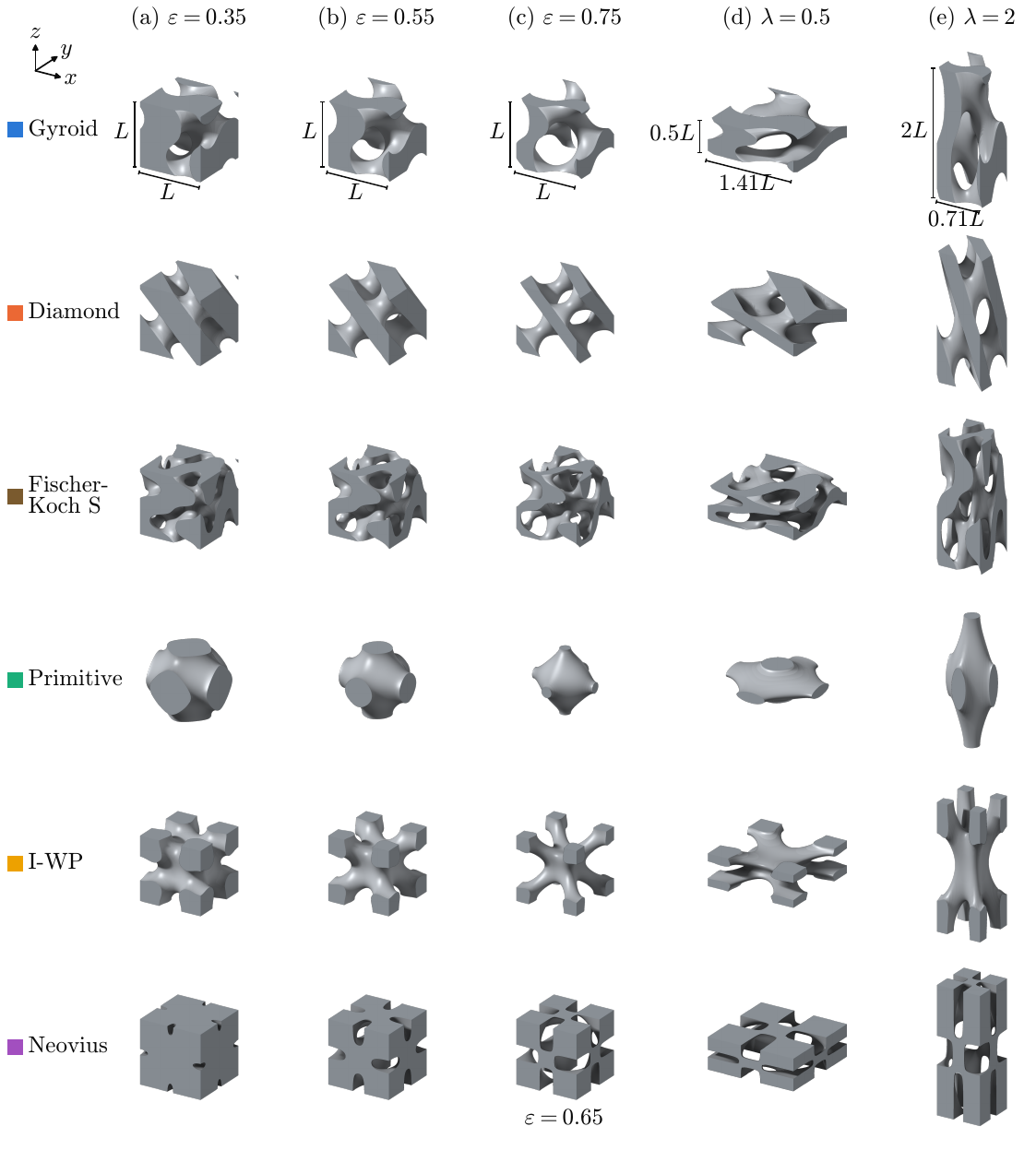}
\caption{Effect of porosity and stretch on the solid of each family (rows). (a--c) Cubic cells at porosity 0.35, 0.55 and 0.75. The Neovius in (c) has porosity 0.65, its highest simulated value, because its solid breaks into separate pieces above 0.68. (d,e) Cells at porosity 0.65 stretched to $\lambda=0.5$ and 2, of size $L\lambda^{-1/2}\times L\lambda^{-1/2}\times L\lambda$, with the stretch axis $z$ vertical and the axes of the top left corner valid for all cells. All cells are drawn at one scale, and the dimension lines of the top row give the cell size.}%
\label{fig:params}
\end{figure}

The threshold $c$ sets the porosity $\varepsilon$, the pore volume divided by the total volume \citep{AlKetan2019}. Raising $c$ thins the walls and widens the channels without changing their topology (figure~\ref{fig:params}). The threshold for a given porosity is found on a fine sampling of $\phi$ with $256^3$ points per cell. This sampling is independent of the simulation grid, and the porosity is therefore a property of the geometry and not of the resolution. Porosities from 0.35 to 0.90 are studied. Three ranges end earlier, at 0.75 for the Primitive, 0.65 for the Neovius and 0.85 for the Fischer--Koch~S, because their solid skeletons break into separate pieces at porosities of about 0.79, 0.68 and 0.90.

Architected parts often use cells that are longer in one direction, to grade the flow and heat transfer of a part or to tune a bone scaffold \citep{Ibhadode2024,Peng2023,Hao2026}. A stretched cell has the lengths
\begin{equation}
L_x = L_y = L\lambda^{-1/2}, \qquad L_z = L\lambda,
\label{eq:stretch}
\end{equation}
so its volume remains $L^3$ and its porosity remains that of the cubic cell. The stretch ratio $\lambda$, which is varied from 0.5 to 2, elongates the cell along $z$ for $\lambda>1$ and flattens it for $\lambda<1$ (figure~\ref{fig:families}(i)). The equal-volume length $L$ is the length scale of every result. A stretch changes the shape of the channels but neither their number nor their connections. A tortuous channel therefore becomes steeper or shallower, and a straight one longer or shorter (figure~\ref{fig:params}).

\subsection{Length scales of the pore space}\label{sec:measures}

\begin{figure}
\centering
\includegraphics[width=\textwidth]{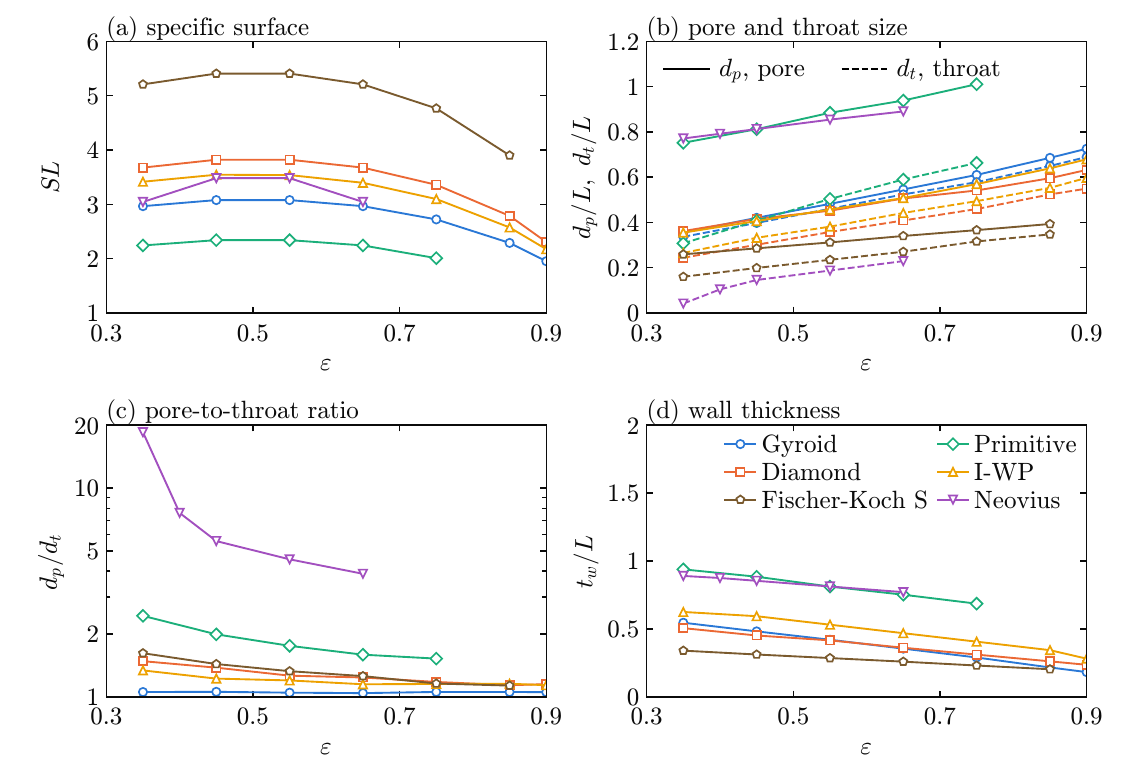}
\caption{Geometric length scales of the cubic cells of the six families against porosity. (a) Specific surface $SL$ of the exact surface. (b) Diameter of the largest pore, $d_p$ (solid), and of the throat, $d_t$ (dashed), over the cell size. (c) Pore-to-throat ratio $d_p/d_t$. (d) Wall thickness $t_w/L$.}%
\label{fig:measures}
\end{figure}

Three lengths, taken from the distance map of the pore and solid spaces, describe the space available to the fluid along its path through a cell \citep[figures~\ref{fig:families}(g) and \ref{fig:measures};][]{Hildebrand1997}. The pore diameter $d_p$ is that of the largest sphere that fits in the pore space, and the throat diameter $d_t$ is that of the largest sphere that can travel through the lattice along a cell axis \citep{MunchHolzer2008}. The wall thickness $t_w$ is that of the largest sphere that fits in the solid. The specific surface $S$ is the wetted area per unit total volume, measured on the exact level set by marching cubes \citep{Lorensen1987}.

The ratio of pore to throat diameter separates the two groups. In the Gyroid at porosity 0.65, the pore and throat diameters are $d_p=0.55L$ and $d_t=0.52L$, so the channel has a nearly uniform section along its length. The Diamond and Fischer--Koch~S channels vary slightly more, with ratios of 1.24 and 1.26. In the Primitive, the same porosity gives chambers of $0.94L$ joined by throats of $0.59L$. The contrast is largest in the Neovius, whose chambers of $0.89L$ are joined by necks of $0.23L$. As the porosity falls to 0.35, close to the value at which the pore space of the Neovius is no longer connected, these necks shrink to $0.04L$ and are 18 times narrower than the chambers. The I-WP lies between the groups, closer to the Gyroid.

The Fischer--Koch~S contains finer channels in the same volume, with walls of only $0.26L$. At porosity 0.65 it has the largest wetted surface ($SL=5.21$), more than twice that of the Primitive ($SL=2.24$). These lengths determine where the flow turns, accelerates and separates in \S\S\,\ref{sec:where}--\ref{sec:held}.
\subsection{Creeping flow through a periodic cell}\label{sec:formulation}\label{sec:problem}

An incompressible Newtonian fluid of density $\rho$ and kinematic viscosity $\nu$ flows through the pore space of one periodic cell, driven by a uniform body force $\boldsymbol{g}$ that represents the mean pressure gradient. In creeping flow, the velocity $\boldsymbol{u}$ and the periodic part of the pressure $p'$ satisfy
\begin{equation}
\boldsymbol{0} = -\frac{1}{\rho}\nabla p' + \nu\nabla^2\boldsymbol{u} + \boldsymbol{g}, \qquad \nabla\cdot\boldsymbol{u}=0,
\label{eq:stokes}
\end{equation}
with no slip on the walls and periodic conditions on the faces of the cell. The superficial velocity $\boldsymbol{U}_\mathrm{s}$ is the velocity averaged over the whole cell volume $V$, with the solid counted as zero \citep{Whitaker1986}, so that the mean speed in the pores is $\Us/\varepsilon$. All velocities are scaled by $\Us$, lengths by $L$ and pressure by $\rho\nu\Us/L$. Equation~(\ref{eq:stokes}) is linear, and each scaled field therefore depends on the geometry alone.

\subsection{Permeability}\label{sec:permeability}

The permeability tensor $\mathsfbi{K}$ relates the superficial velocity to the driving force through Darcy's law \citep{Whitaker1986},
\begin{equation}
\boldsymbol{U}_\mathrm{s} = \frac{1}{\nu}\,\mathsfbi{K}\cdot\boldsymbol{g},
\label{eq:darcy}
\end{equation}
and it is reported as $\mathsfbi{K}/L^2$. A cubic cell of these families has an isotropic tensor because of its cubic symmetry \citep{Torquato2002}, whereas a cell stretched along $z$ has two independent components, $K_{xx}=K_{yy}$ across the stretch and $K_{zz}$ along it. The permeability along the flow, $K$, sets the Darcy pressure drop against which the inertial drag is measured.

\subsection{Tortuosity}\label{sec:tortuosity}

The local direction of the flow is described by the angle $\theta$ between the velocity and the mean flow direction, with $\cos\theta = u_x/|\boldsymbol{u}|$ for a mean flow along $x$. The hydraulic tortuosity
\begin{equation}
\tau_h = \frac{\int_V |\boldsymbol{u}|\,\mathrm{d}V}{\int_V u_x\,\mathrm{d}V} = \frac{\int_V u_x \sec\theta\,\mathrm{d}V}{\int_V u_x\,\mathrm{d}V}
\label{eq:tau}
\end{equation}
is therefore the flux-weighted mean of $\sec\theta$ \citep{Koponen1996,Duda2011}. It is the factor by which the path of a fluid particle exceeds its displacement along $x$, averaged over the flux that the particle carries. The tortuosity equals one when the fluid moves straight along $x$ everywhere, and it grows as the flow is deflected. The supplementary material (\S\,{S4}) describes the turning of the fluid in detail.

\subsection{Drag at finite Reynolds number}\label{sec:drag-def}

At a finite Reynolds number, the fluid is accelerated through the pore space as well as sheared. The velocity then satisfies the full Navier--Stokes equations,
\begin{equation}
\frac{\partial\boldsymbol{u}}{\partial t} + (\boldsymbol{u}\cdot\nabla)\boldsymbol{u} = -\frac{1}{\rho}\nabla p' + \nu\nabla^2\boldsymbol{u} + \boldsymbol{g}, \qquad \nabla\cdot\boldsymbol{u}=0,
\label{eq:ns}
\end{equation}
with the boundary conditions of (\ref{eq:stokes}), and the pressure drop over a cell rises above its Darcy value $\Delta p_D=\mu UL/K$. The rise is expressed here in the Forchheimer form
\begin{equation}
\frac{\Delta p}{\Delta p_D}=1+F\,Re_K,\qquad Re_K=\frac{U\sqrt{K}}{\nu},
\label{eq:forch}
\end{equation}
with $U$ the superficial velocity and $K$ the creeping-flow permeability along the flow. The flow rate is given by the cell Reynolds number $Re_L=UL/\nu$. A constant $F$ corresponds to Forchheimer's law \citep{Whitaker1996}, whereas $F$ is treated here as a function of $Re_K$. The extra drag of inertia is the excess $\Delta p/\Delta p_D-1$.

\subsection{Numerical method}\label{sec:method}

Equation~(\ref{eq:stokes}) is solved with a lattice-Boltzmann method on the D3Q19 lattice \citep{Qian1992,Kruger2017}. The collision uses two relaxation times with the parameter $\Lambda=3/16$, for which the wall position, and hence the permeability, does not depend on viscosity \citep{Ginzburg2008}. The equilibrium is linear in velocity, so that the scheme recovers the Stokes limit exactly. Walls follow the level set through the central linear interpolation of \citet{Ginzburg2008}. The distance to the wall along each lattice link comes from $\phi$, so that the fluid is bounded by a smooth surface rather than a staircase of voxels. Each cell has $N=96$ lattice nodes per length $L$, except for the Fischer--Koch~S, which uses 128 because its channels are finer, and the Neovius below porosity 0.40, which uses 144 because its necks close. A solution is regarded as converged when the mean velocity changes by less than $10^{-7}$ of its value over 500 steps.

The creeping-flow dataset has 698 solutions with flow along $x$ or $z$, and along $y$ in six cases. Of these, 236 are for the Neovius and Fischer--Koch~S. The supplementary material lists every computation (figure~S1). Appendix~\ref{app:validation} shows that the method reproduces the drag of a sphere array within $0.2\,\%$. At $N=96$ the permeability is within $0.2\,\%$ of its grid limit, and for the Neovius and Fischer--Koch~S it is within $0.5\,\%$ of its value at $N=160$.

The inertial runs solve (\ref{eq:ns}) with the same scheme and an equilibrium quadratic in velocity, which retains the convective term. Their relaxation times fall to 0.501, at which the interpolated walls became unstable, and their walls are therefore represented by voxels. This lowers the creeping-flow permeability by 1.4\,\% in the median, so each run is normalised by the permeability of its own voxel geometry. The box holds three cells in each direction for the Gyroid, Diamond and Neovius, four for the Primitive and two for the Fischer--Koch~S, while for the I-WP it holds five cells above $Re_L=200$. Most runs use $N=64$, and the Fischer--Koch~S runs use $N=96$. Finer grids, with $N$ from 96 to 224, are used for the Primitive near $Re_L=300$, for the tightest cells and for every run at $Re_L$ of 1000 and 2000. Most of these fastest runs are large-eddy simulations (LES), in which the Smagorinsky model with a constant of 0.1 represents the scales below the grid \citep{Smagorinsky1963}. This model was chosen for its robustness, since its viscosity follows from the local populations alone. With a constant coefficient, however, its viscosity does not vanish at the walls, unlike that of wall-adapting models \citep{Nicoud1999}, and it lowers the inertial part of the drag by up to 19\,\% where runs with and without it can be compared. The equations are advanced in time in all runs, and steady flow is not assumed in any of them. The Kolmogorov length follows from the mean dissipation, which equals the work of the pressure drop. The grid spacing is 1.4 times this length in the median near $Re_L=300$ and at most 2.1 times in nine runs out of ten, whereas at $Re_L$ of 1000 and 2000 it is 2.6 and 3.7 times in the median. The smallest scales are therefore not resolved in the fastest runs, whose drag also depends on the subgrid-scale model. The supplementary data give the box, grid and model of every run.

A constant body force drives the flow. A run starts from rest or, when a case is computed at several speeds, from the flow at the next lower speed, and a small random disturbance of 5\,\% of the mean velocity is added. Each run first lasts at least the shortest of 20 flow-through times, five viscous times and $4\times10^5$ steps, so that the disturbance can grow or decay. It then ends when the mean velocity is steady to the tolerance above or, in unsteady flow, when two successive averages over $10^4$ steps agree within 0.2\,\%. Runs that meet the first condition are called steady in this paper, and the others are called unsteady. The names refer to the flow rate through the box, and weak oscillations can remain in a run called steady, above all in boxes of one cell. Their effect on the drag is small, because the flow rate of such a run is nearly constant. The drag of an unsteady run is computed from the mean velocity over its last $10^5$ steps, in which the flow passes through the box between one and five times in most runs. In 32 of the 636 unsteady runs, the velocity still drifted over this period, and the mean over the last $10^4$ steps is used instead (appendix~\ref{app:uncertain}). The onset of inertia is measured with runs at $Re_L$ of 1 and 3 for every lattice and flow direction. At these speeds one cell is sufficient, and 283 of the 368 pairs of lattice and flow direction use a box of one cell, on 64 to 128 nodes and without a subgrid-scale model. These slow runs need no disturbance and end as soon as they are steady. In four control cases, this box gives the same onset of inertia as the larger boxes within 0.5\,\%.

Table~\ref{tab:accuracy} lists the grid, the box, the subgrid-scale model and the known error of every set of runs on which a conclusion rests. The largest uncertainty is found in the tightest cells and in the runs above $Re_L=900$, as appendix~\ref{app:uncertain} describes.

\begin{table}
\centering\footnotesize\setlength{\tabcolsep}{4pt}
\caption{Accuracy of the runs behind each result. $N$ is the number of nodes per cell length, or per box edge for the random media.}
\label{tab:accuracy}
\begin{tabular}{@{}>{\raggedright\arraybackslash}p{27mm}>{\raggedright\arraybackslash}p{23mm}>{\raggedright\arraybackslash}p{24mm}>{\raggedright\arraybackslash}p{54mm}@{}}
\toprule
Runs & Grid and box & Turbulence model & Known error \\
\midrule
Creeping flow, TPMS & $N=96$ to 144, one cell & none & $K$ within 0.2\,\% of the grid limit, 0.7\,\% in the stretched Neovius \\
Onset coefficient $A$ & $N=48$ (32 for 102 lattices), one cell & none & $AK/L^2$ within 3\,\% in the median against inertial runs, 8\,\% for nine pairs in ten, 45\,\% at most in the stretched Neovius \\
Low-speed runs of the blind test, $Re_L=1$ and 3 & $N=64$ to 128, one cell & none & $A$ within 0.5\,\% of that in larger boxes and within 0.6\,\% of that on $N=160$ in five networks, within 2\,\% of that on $N=192$ in the cubic Neovius from $N=96$ on \\
Drag of the lattices, $Re_L\leq300$ & $N=64$ or 96, two to five cells per edge & subgrid-scale model in 44 of 1586 runs, in the tightest cells & inertial part moves by 4\,\% in the median on finer grids, in the I-WP by 7\,\% at porosity 0.65 and by up to 48\,\% below 0.5 \\
Drag of the lattices, $Re_L\approx1000$ and 2000 & $N=96$ to 224, two to five cells per edge & LES in 111 of 134 runs & model lowers the inertial part by 6 to 19\,\% where both were run \\
Drag of the 17 other media & $N=64$ to 192, one to three cells, or one box & subgrid-scale model in 6 of 270 runs up to $Re_L=500$ and in all 26 above & box size changes $K$ by up to 6\,\%, more in the fibre mat \\
Drag balance, lattices & $N=64$, two cells per edge & none & parts add up to within 4\,\% of the pressure drop at $Re_L=100$, 7 to 14\,\% below it at $Re_L=300$ \\
\bottomrule
\end{tabular}
\end{table}

A separate set of runs is used to evaluate the drag balance of \S\,\ref{sec:exact} for the six cubic lattices at porosity 0.65. It uses the same scheme with voxel walls and no subgrid-scale model, on 64 nodes per cell length. The body force is adjusted during each run so that the flow rate remains constant. The box holds two cells in each direction, because in one cell the jets of the Primitive and I-WP at $Re_L=300$ remain ordered and the drag falls far below that of larger boxes. Each run starts from the Stokes flow with a small disturbance that differs from cell to cell. Earlier runs, most of them in one cell, show the influence of the box and of the start, and runs on 96 nodes show that of the grid.

\begin{figure}
\centering
\includegraphics[width=0.8\textwidth]{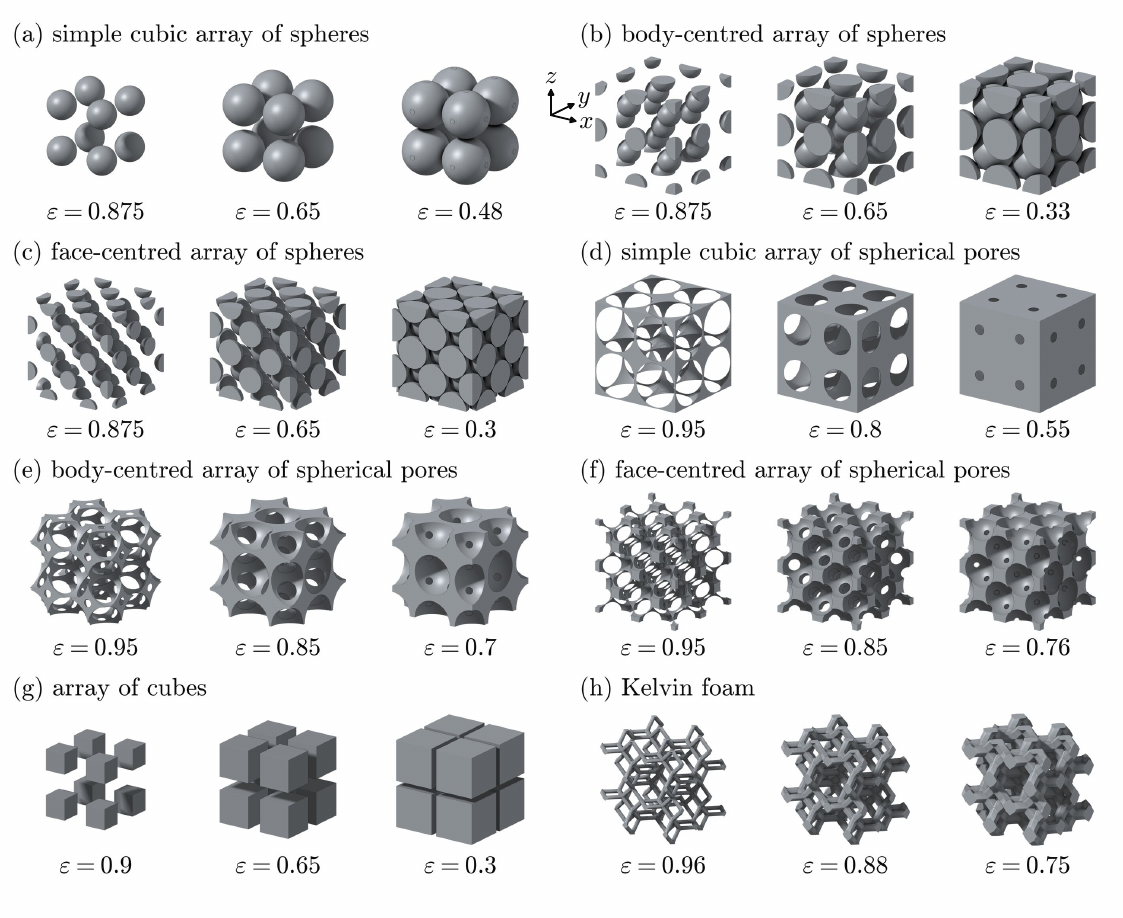}
\caption{The ordered comparison media, solid shown, at three porosities within the range of their runs, $2\times2\times2$ cells of each array. (a--c) Simple cubic, body-centred and face-centred arrays of spheres. (d--f) The same arrays of spherical pores in a solid matrix, connected through circular windows. (g) Array of cubes. (h) Kelvin foam, the open-cell foam of a body-centred lattice of cells, one periodic box. Each array is drawn as a cube of edge $2L$ and the foam box as a cube of edge $L$, with the axes of the top row, and the mean flow runs along $x$.}
\label{fig:mediaordered}
\end{figure}

\begin{figure}
\centering
\includegraphics[width=0.84\textwidth]{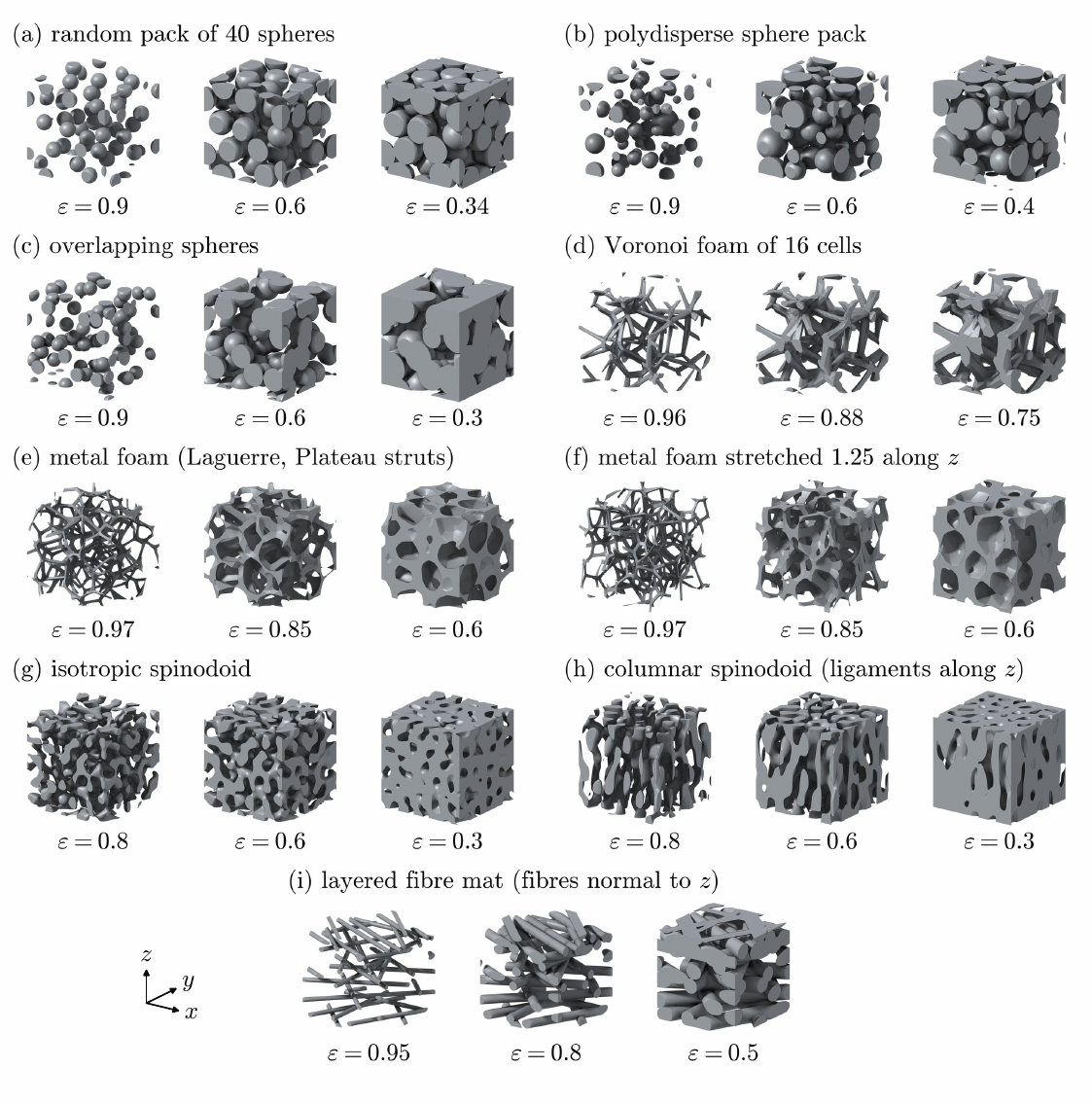}
\caption{The random comparison media, solid shown, at three porosities within the range of their runs, one periodic box of edge $L$ of the first of three realisations, with the axes of the lower left corner. (a) Random pack of 40 spheres. (b) Polydisperse sphere pack. (c) Overlapping spheres. (d) Voronoi foam of 16 cells. (e) Open-cell metal foam, a Laguerre tessellation of 40 cells of unequal size with struts of Plateau-border section. (f) The same foam with its cells stretched by 1.25 along $z$. (g) Isotropic spinodoid, a level cut of a Gaussian random field. (h) Columnar spinodoid with ligaments along $z$. (i) Layered fibre mat with fibres in planes normal to $z$. At the highest porosities the pieces of solid that are not connected to the rest are held fixed in the runs.}
\label{fig:mediarandom}
\end{figure}

The work of the pressure drop is compared with the viscous dissipation, which is the product of the viscous stress and the velocity gradient. The stress comes from the non-equilibrium part of the populations, and the gradient from central differences between the nodes. Means and fluctuations are averaged over 20 flow-through times, or over 100 in the Primitive and I-WP at $Re_L=300$, after an initial period of 45 at $Re_L=100$ and 30 or 40 at $Re_L=300$. The initial period is long because the first steady state can be unstable. In one cell, the Diamond at $Re_L=100$ changes after about 15 flow-through times to a steady state with a 9\,\% higher pressure drop. In two cells the pressure drop is the same, but the steady velocity differs by 0.2$\,\Us$ (root mean square) between neighbours along $z$. In the Fischer--Koch~S, Primitive, I-WP and Neovius, one-cell runs at this $Re_L$ that start from the unsteady flow at $Re_L=300$ return to the steady state of the two-cell runs. In a plane channel, the procedure recovers the permeability within 0.1\,\% and the balance of work and dissipation within 0.5\,\%. For the comparison media of figures~\ref{fig:mediaordered} and \ref{fig:mediarandom}, described in \S\,\ref{sec:media}, the balance is taken from the flow fields stored on 96 nodes per box edge.

\subsection{Comparison media}\label{sec:media}

Seventeen other media, computed with the same solver, walls and resolution, are used to examine whether the findings hold beyond TPMS lattices. Ten of them are classic media. They are simple cubic, body-centred and face-centred arrays of spheres and of spherical pores, an array of cubes, random packs of 40 spheres, a Kelvin foam \citep{Thomson1887}\ and Voronoi foams of 16 cells \citep{Zhu2000}. Figure~\ref{fig:mediaordered} shows the ordered ones.

Seven random media add the disorder of real materials. An open-cell metal foam is built as a Laguerre tessellation of 40 cells of unequal size \citep{Redenbach2009}\ with struts of Plateau-border section \citep{WeaireHutzler2000}, and the same foam is also used with its cells stretched. The other five are an isotropic and a columnar spinodoid, each cut from a Gaussian random field \citep{Soyarslan2018,Kumar2020}, overlapping spheres, a polydisperse sphere pack \citep{Torquato2002}\ and a layered fibre mat \citep{TomadakisSotirchos1993}. All media with a random structure are shown in figure~\ref{fig:mediarandom}.

The porosities of these media range from 0.30 to 0.97. Lengths are scaled by the edge of the cell in the ordered arrays and by the edge of the periodic box in the random media. The sphere arrays reproduce the permeability of \citet{ZickHomsy1982} to within 4\,\%, and the dense random packs reproduce the drag of \citet{HillKochLadd2001b} to within 9\,\% (appendix~\ref{app:validation}). The creeping flow through these media, the size of their boxes and the test of the permeability laws on them are given in \S\,{S5} of the supplementary material.
\section{Where inertial drag comes from}\label{sec:where}

\subsection{The Stokes flow as the reference}\label{sec:base}

\begin{figure}
\centering
\includegraphics[width=\textwidth]{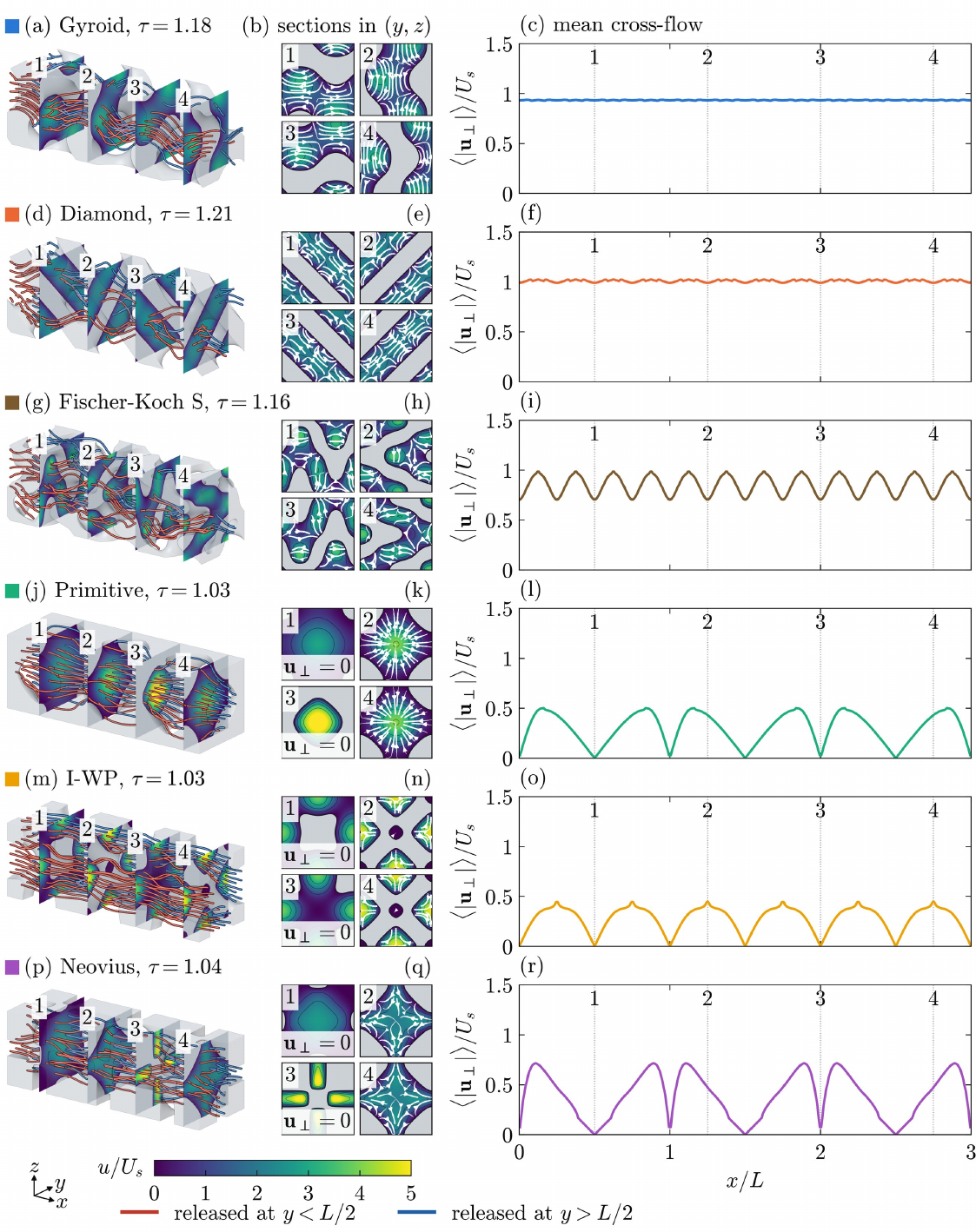}
\caption{Creeping flow through three cells of each family at porosity 0.65, mean flow along $x$, the tortuous networks in the upper three rows and the pore--throat networks in the lower three. (a,d,g,j,m,p) Solid drawn semi-transparent, sections at $x/L=0.5$, 1.25, 2 and 2.75 (numbered 1 to 4) coloured by the streamwise velocity $u/\Us$, and dye paths released from the inlet face at $y<L/2$ (red) and $y>L/2$ (blue). (b,e,h,k,n,q) The four sections viewed along $x$, with streamlines of the cross-flow $(u_y,u_z)$ drawn with a width that grows with the cross-flow speed and thin contours of $u/\Us$ at 1 to 4; $\boldsymbol{u}_\perp=0$ marks sections on which the cross-flow vanishes. (c,f,i,l,o,r) Section-mean cross-flow speed $\langle|\boldsymbol{u}_\perp|\rangle/\Us$ along the column, dotted lines at the four sections. The colour scale saturates in the Primitive throat and the Neovius neck (section 3), where $u/\Us$ reaches 5.6 and 5.3.}
\label{fig:flow3d}
\end{figure}

The inertial drag is measured relative to the Stokes flow in the same pores, which takes two different forms in the six networks (figure~\ref{fig:flow3d}). In the Gyroid, Diamond and Fischer--Koch~S, the channels wind and the fluid turns with them. Every section carries a cross-flow of about the strength of the superficial velocity, and the hydraulic tortuosity is 1.16 to 1.21 at porosity 0.65. In the Primitive, I-WP and Neovius, the channels run straight, and the fluid accelerates through each throat and spreads in the next chamber. The cross-flow vanishes on the mirror planes between them, and the tortuosity is only 1.03 to 1.04.

The resistance of a tortuous network is thus distributed along the whole path of the flow, whereas that of a pore--throat network is concentrated in the throats. Convective acceleration is associated mainly with turning in the first group and with contraction and expansion in the second. The supplementary material shows how porosity and cell stretch modify the two forms (\S\,{S4}).

\subsection{An exact relation for the extra drag}\label{sec:exact}

The extra drag of inertia can be traced to its place in the pores by an exact relation. Let $\boldsymbol{u}_S$ be the Stokes flow with the same superficial velocity, and write the velocity as $\boldsymbol{u}_S+\boldsymbol{v}+\boldsymbol{u}'$, where $\boldsymbol{v}$ is the change of the mean flow and $\boldsymbol{u}'$ is the fluctuation. Over a periodic cell, convection does no net work, so the work of the pressure drop equals the viscous dissipation. The change $\boldsymbol{v}$ carries no net flow and vanishes on the walls. The mean product of its gradient with that of the Stokes flow is therefore zero, and
\begin{equation}
\frac{\Delta p}{\Delta p_D}-1=\frac{\langle|\nabla\boldsymbol{v}|^2\rangle}{\langle|\nabla\boldsymbol{u}_S|^2\rangle}+\frac{\langle|\nabla\boldsymbol{u}'|^2\rangle}{\langle|\nabla\boldsymbol{u}_S|^2\rangle}.
\label{eq:exact}
\end{equation}
The relation contains no model and no constant. It was derived by \citet{Fukagata2009}\ for a periodic duct of arbitrary shape and, with solid walls, it carries over to every periodic porous medium and to every Reynolds number for which the flow is statistically steady.

The two terms separate the two ways in which inertia adds drag. The first arises from the change of the mean flow relative to the Stokes flow, and the second from unsteadiness. Neither can be negative, so the drag at a given flow rate can never fall below its Darcy value. This bound follows from the minimum-dissipation theorem of Helmholtz and is known for porous media \citep{UnglehrtManhart2024}. Relation (\ref{eq:exact}) also gives the size of the excess and its location in the pores.

An exact split of the drag of a sphere pack into friction and pressure parts is also known \citep{UnglehrtManhart2023}. In (\ref{eq:exact}), the product of the two gradients vanishes only in the mean. A map of the first term therefore shows the dissipation of the change $\boldsymbol{v}$, and not the local rise of the total dissipation.

\subsection{The balance in simulated flows}\label{sec:balance}

\begin{figure}
\centering
\includegraphics[width=0.95\textwidth]{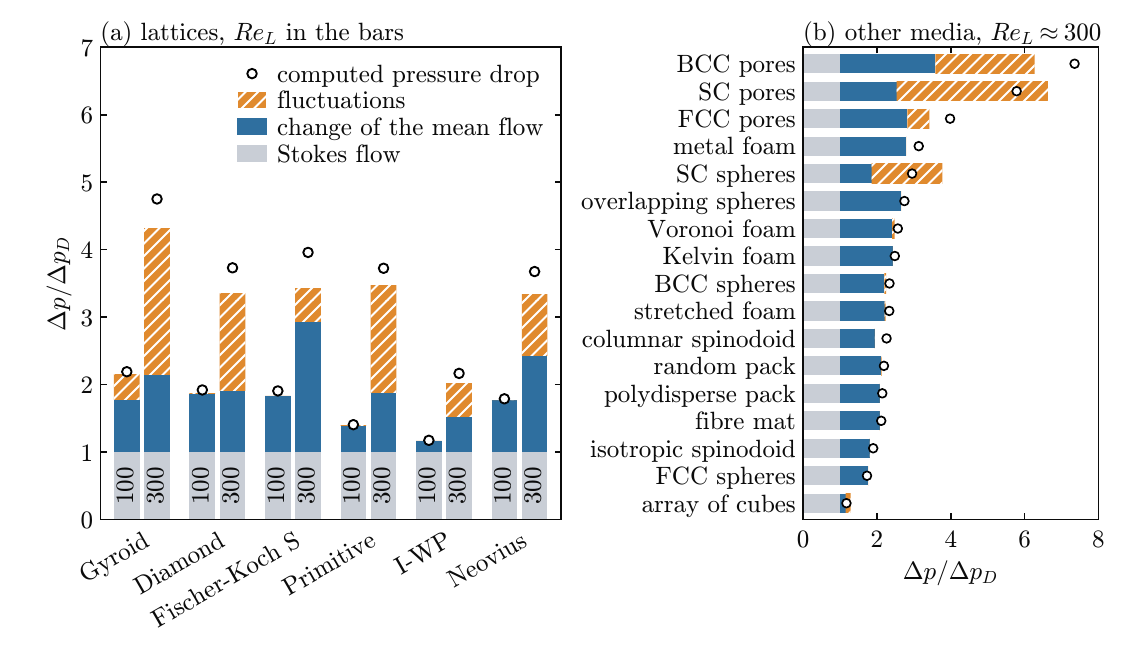}
\caption{Balance of the pressure drop, divided by its Darcy value. The bars add the dissipation of the Stokes flow, of the changed mean flow and of the fluctuations, as in (\ref{eq:exact}). The circles are the pressure drops computed in the same runs. (a) The six cubic lattices at porosity 0.65 with flow along $x$, in boxes of two cells per edge, at the approximate $Re_L$ written in the bars. (b) The seventeen other media at $Re_L\approx300$.}%
\label{fig:balance}
\end{figure}

The relation can be tested in simulated flows because its two sides are computed independently, the pressure drop from the work of the body force and the dissipation from the velocity fields (figure~\ref{fig:balance}). At $Re_L=100$, the three parts add up to within 4\,\% of the pressure drop in all six lattices, whereas at $Re_L=300$ their sum lies 7 to 14\,\% below it. Relative to the extra drag alone, the difference at $Re_L=300$ is 9 to 18\,\%. These runs contain no subgrid-scale model, so the difference is attributed to the grid, which underestimates the gradients in the thin shear layers at the walls. On a grid of 96 nodes, the sum lies 3 to 8\,\% below the pressure drop in all six lattices, compared with 7 to 14\,\% on 64 nodes. In the seventeen other media, the sum lies within 5\,\% of the pressure drop in ten and within 15\,\% in sixteen. It is 11 to 15\,\% too low in the metal foam, the body-centred and face-centred pores and the columnar spinodoid. These are the four media whose fields required a subgrid-scale model, and the dissipation of that model, 3 to 6\,\% of the pressure drop, is not included in the sum. The simple cubic spheres are the exception, with a difference of 28\,\%, because their flow is unsteady and only one instant of it was stored for the fluctuations.

The balance separates two kinds of inertial drag. The shares given below are fractions of the sum of the two parts. In a steady flow, all of the extra drag comes from the change of the mean flow. This is nearly the case at $Re_L\approx300$ in the foams, packs, spinodoids and the fibre mat, where the fluctuations in the computed box carry at most 4\,\% of it. In the lattices the flow at this Reynolds number is unsteady, and the fluctuations carry 20\,\% of the extra drag in the Fischer--Koch~S and 38 to 65\,\% in the other five. At $Re_L=100$ only the Gyroid is clearly unsteady, and its fluctuations carry 32\,\% of the extra drag, compared with less than 0.1\,\% in the other five lattices.

The sum of the two parts is known more accurately than the division between them. A box of one cell makes all cells of the medium oscillate together, so that the division depends on the size of the box. In the Gyroid at $Re_L=100$, the share of the fluctuations rises from 10\,\% in one cell to 32\,\% in two, although the pressure drop changes by only 0.2\,\%. The flow then repeats only after two cells along $x$, which a box of one cell cannot represent. The division also depends on the start in the Fischer--Koch~S at $Re_L=300$. In one cell, the oscillations that remain after a start from the Stokes flow carry 5\,\% of the extra drag, whereas they carry 19\,\% after a start from a strongly unsteady flow, and the pressure drop is only 2\,\% lower. Refinement of the grid from 64 to 96 nodes at $Re_L=300$ changes the share by up to 2 percentage points in five lattices and by 6 in the Neovius, and the pressure drop by up to 9\,\%. The averages on the finer grid cover only 15 flow-through times, so that a part of these changes may come from the averaging.

The pressure drops at $Re_L=300$ lie within 3\,\% of those of the main runs in the Gyroid, Diamond, Fischer--Koch~S and Neovius, and within 5\,\% in the Primitive and I-WP. The larger difference in these two is consistent with their slow variation in time, since averages over five flow-through times range from 3.5 to 4.0 in the Primitive.

\subsection{Spatial distribution of the extra dissipation}\label{sec:map}

\begin{figure}
\centering
\includegraphics[width=\textwidth]{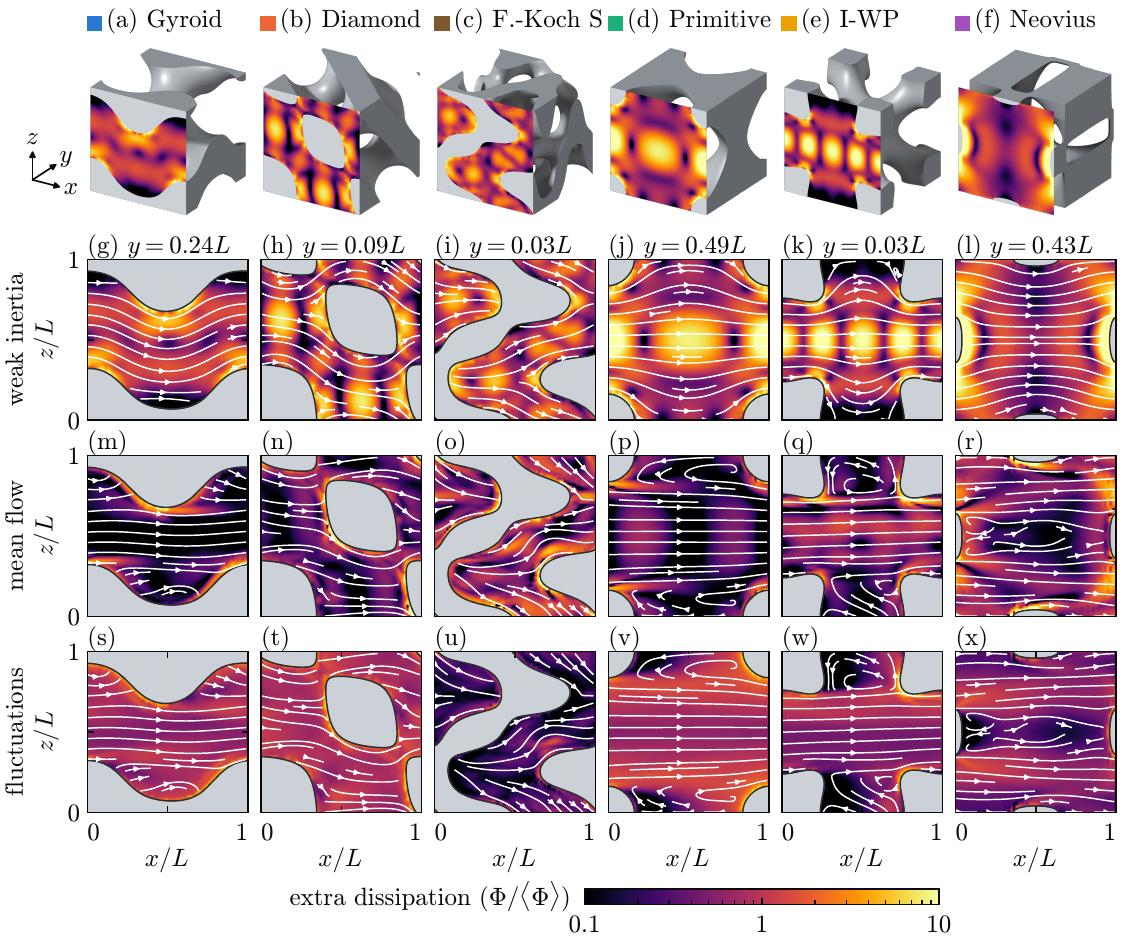}
\caption{Place of the extra drag in the six lattices at porosity 0.65, with the mean flow along $x$. (a--f) The cell cut at one section of constant $y$, with the map of (g--l) on the cut. The axes hold for all cells. (g--l) The same sections seen along $y$ at weak inertia. (m--r) The change of the mean flow and (s--x) the fluctuations at $Re_L=300$. The colour shows the dissipation $\Phi=2\,\mathsf{S}(\boldsymbol{w}):\mathsf{S}(\boldsymbol{w})$, where $\mathsf{S}$ is the strain rate, the symmetric part of the velocity gradient. The velocity $\boldsymbol{w}$ is the first correction $\boldsymbol{u}_1$ to the Stokes flow in (g--l), the change $\boldsymbol{v}$ of the mean flow in (m--r) and the fluctuation $\boldsymbol{u}'$ in (s--x), where $\Phi$ is averaged in time. The mean of $\Phi$ over the cell equals that of the squared gradient in (\ref{eq:exact}). In (g--l), $\Phi$ is divided by its own mean over the cell. In (m--x), it is divided by the mean of the sum of the two parts, so that (m--r) and (s--x) can be compared. White lines are in-plane streamlines of the Stokes flow in (g--l) and of the mean flow in (m--x). Grey is solid.}%
\label{fig:maps}
\end{figure}

Relation (\ref{eq:exact}) also shows where in the pores the extra drag arises. The first of its two parts comes from the change of the mean flow relative to the Stokes flow, and the second from the velocity fluctuations of the unsteady flow. Each part is an average of a squared velocity gradient over the pore space and can therefore be mapped. Figure~\ref{fig:maps} shows these maps for the six networks, first at weak inertia, where the flow is steady and only the first part exists, and then at $Re_L=300$, where the two parts are shown separately. At weak inertia, the two kinds of network differ clearly. In the tortuous networks, the fluid turns everywhere in the channels, and the extra dissipation is correspondingly distributed along them, with half of it in 17 to 21\,\% of the pore volume (figure~\ref{fig:maps}(g--i)). In the pore--throat networks, half of the extra dissipation occupies only 5 to 13\,\% of the pore volume (figure~\ref{fig:maps}(j--l)). It lies along the axis of the jets and at the rims of the throats, where the fluid accelerates and decelerates. The sides of the chambers, taken as the pore space beside the straight lanes in the wider half of the cell, fill 30 to 42\,\% of the pore volume but hold only 9 to 14\,\% of the extra dissipation. The maps show the dissipation computed from the strain rate, whose mean over the cell equals that of the squared gradient in (\ref{eq:exact}). The two definitions are compared in \S\,{S6} of the supplementary material.

At strong inertia, the contribution of the change of the mean flow moves to the walls (figure~\ref{fig:maps}(m--r)), and the cores of most channels, where the extra dissipation is large at weak inertia, contribute little. In every lattice, 58 to 72\,\% of this contribution lies within $0.05L$ of a wall, in a layer that holds 19 to 45\,\% of the pore volume and spans about three grid intervals. In the correction of weak inertia, the same layer holds 30 to 52\,\% of the extra dissipation. The share rises in every lattice, and least in the Neovius, from 49 to 60\,\%. Inertia flattens the velocity profile across the core and steepens it at the wall, and the steep gradient at the wall accounts for most of the dissipation.

In the tortuous networks, this wall layer follows the channels along their whole length, and each eighth of the cell along the flow holds between 10 and 15\,\% of the contribution. In the pore--throat networks, the layer is strongest at the throats. The half of the Primitive cell that contains the throat holds 71\,\% of the contribution in 35\,\% of the pore volume, and the largest values occur just ahead of the throat, where the jet meets the converging wall. The corresponding half holds 69\,\% in 44\,\% of the pore volume in the I-WP, and 54\,\% in 37\,\% in the Neovius.

The dissipation of the fluctuations is distributed more evenly (figure~\ref{fig:maps}(s--x)). Half of it occupies 20 to 35\,\% of the pore volume. In the Gyroid and Diamond it is almost uniform along the channels, whereas in the Primitive the fluctuations grow along the jet and are strongest just ahead of the next throat.

These maps answer the first question of the paper for the lattices considered. Inertial drag arises where the walls turn or accelerate the fluid, which happens all along the channels of a tortuous network and at the throats of a pore--throat network. The topology of the pore space thus determines the location of the extra drag, and the next two sections show that it also affects its magnitude.
\section{Onset of inertia from creeping flow}\label{sec:onset}

At weak inertia, relation (\ref{eq:exact}) gives the drag without any inertial simulation, because the change of the flow is then proportional to the Reynolds number and solves a linear Stokes problem forced by the convection of the Stokes flow. The coefficient $A$ of the excess drag, $\Delta p/\Delta p_D-1=A\,Re_K^2$, is the dissipation of this change and follows from two creeping-flow solutions without a fitted constant.

The theoretical basis of this limit was established by homogenisation. \citet{MeiAuriault1991} showed that the first inertial correction to Darcy's law follows from a sequence of linear Stokes problems, and related it to this dissipation for an isotropic medium. \citet{SkjetneAuriault1999} then expressed the correction directly as the dissipation of the first change of the flow, which is the form used here. \citet{BalhoffMikelic2010} showed that the higher coefficients also follow from successive Stokes problems, which they solved up to fifth order for a sinusoidal duct and confirmed with inertial simulations. Such problems have also been solved for square arrays of cylinders \citep{To2016}, and for six two-dimensional cells and two images of a sandstone, for which the results matched simulations at weak inertia \citep{Pauthenet2018}.

Here both solutions were computed for all 282 lattices of this paper, cubic and stretched, with a finite-difference Stokes solver on 32 or 48 cells per edge, whose permeabilities agree with the lattice-Boltzmann values within 1\,\% in the median. The prediction is tested against inertial runs at $Re_L$ of 1 and 3 for all 368 pairs of lattice and flow direction. The ratio of the excess drag to $Re_K^2$ falls between these two Reynolds numbers, by 2\,\% in the median but by up to 29\,\% in some lattices. The value of $A$ from the runs is therefore defined as the limit at zero Reynolds number. It is extrapolated from the two runs with a correction in $Re_L^2$, which lies below 4\,\% of the value at $Re_L=1$.

\begin{figure}
\centering
\includegraphics[width=\textwidth]{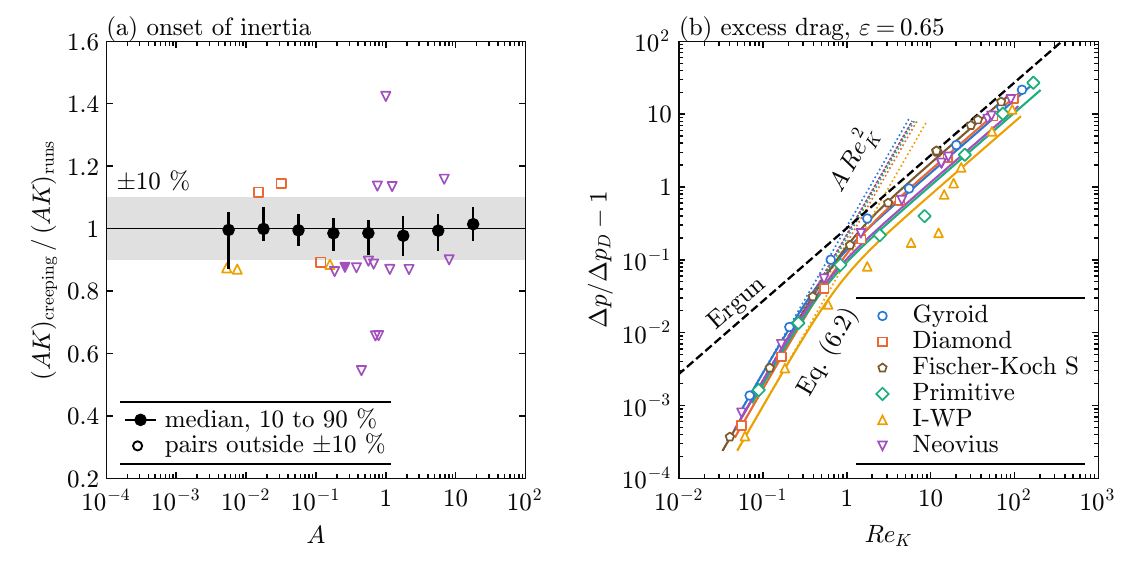}
\caption{Onset of inertia. (a) Excess drag per unit $Re_L^2$ in the limit of weak inertia, $AK/L^2$, predicted from two creeping-flow solutions and divided by the value from inertial runs, for 368 pairs of lattice and flow direction. The value from the runs is extrapolated to $Re_L=0$ from $Re_L$ of 1 and 3. Each value of $A$ is multiplied by the permeability of its own solver. Black circles are medians over half a decade of $A$, with bars from the 10th to the 90th percentile. The 21 pairs outside the grey band of $\pm10\,\%$ are shown one by one in the symbols of (b), open for the stretched cells and filled for the only cubic one, a Neovius. (b) Excess pressure drop of the cubic cells at porosity 0.65 with flow along $x$. The symbols are inertial runs. The dotted lines are the weak-inertia limit $A\,Re_K^2$ with $A$ from creeping flow. The solid lines are the proposed two-number drag law (\ref{eq:twonumber}) of \S\,\ref{sec:twonumber}, with constants fitted without the family shown. The dashed line is the law of \citet{Ergun1952} at this porosity.}%
\label{fig:onset}
\end{figure}

For 273 of the 368 pairs, the prediction was made before the inertial runs existed, and these pairs thus constitute a blind test. The values of $A$ span more than four decades. At equal $Re_L$, the predicted excess drag agrees with the runs within 3\,\% in the median and within 8\,\% for nine pairs in ten (figure~\ref{fig:onset}(a)), and the pairs of the blind test alone give the same two errors. Four pairs differ by more than 16\,\%, and the worst by about 45\,\%. All four are stretched Neovius cells, whose throats span few grid cells. When these four pairs are solved again on 64 cells per edge, the worst error falls to 10\,\% and the others to at most 6\,\%, which identifies the grid of the Stokes solver as the main source of these errors. The errors quoted above and figure~\ref{fig:onset}(a) retain the original predictions. They refer to the coefficient $AK/L^2$, that is to the excess drag at equal $Re_L$. When each $A$ is instead compared per unit $Re_K^2$, with the permeability of its own solver, the errors are 3\,\% in the median, 9\,\% for nine pairs in ten and 59\,\% at most.

The inertial runs also depend on the grid, which was refined in two tests (table~{S4} of the supplementary material). The first test uses cubic cells at porosity 0.65 and takes the excess drag at $Re_L=3$ as a measure of $A$. In five networks, the value on 64 nodes per cell lies within 0.6\,\% of its value on 160 nodes, whereas in the Neovius the value on 64 nodes is 8\,\% below that on 192 nodes. From 96 nodes on, the value in the Neovius remains within 2\,\% at porosities of 0.55, 0.60 and 0.65, although the change with the grid is not monotonic. The 61 Neovius pairs that had first been run on 64 nodes were therefore repeated on 128 nodes. This changed $A$ by 4\,\% in the median and by at most $-16$ and $+10$\,\%, and the repeats replace the first runs. The second test refines stretched cells of the other five networks, with $\lambda=0.5$ and 2 at porosities of 0.45 and 0.65. At $Re_L=3$, the excess drag on the original grids lies within 1.5\,\% of its value on the finer grid in the median and within 5\,\% in all 20 cells. For $A$ itself, these two differences are 2 and 9\,\%, because it also uses the runs at $Re_L=1$, where the excess is often below 0.1\,\% of the pressure drop and thus more sensitive to numerical errors. At strong inertia such errors matter less, because the excess then grows as $A^{1/2}$, so that an error in $A$ enters the drag with at most half its size.

The coefficient $A$ alone does not predict the drag at strong inertia. In the cubic cells at porosity 0.65, the excess follows $A\,Re_K^2$ only up to $Re_L$ of about 10 (figure~\ref{fig:onset}(b)). Higher orders of the expansion do not extend this range far. The series was derived for pore Reynolds numbers of order one or less \citep{BalhoffMikelic2010}, and in arrays of cylinders it fails once the correction to Darcy's law becomes appreciable \citep{To2016}. The growth of the drag beyond the onset therefore requires the inertial flow itself, which \S\,\ref{sec:held} describes, and one further property of the geometry, which \S\,\ref{sec:twonumber} introduces.
\section{Growth of the drag in the six networks}\label{sec:held}

\begin{figure}
\centering
\includegraphics[width=0.95\textwidth]{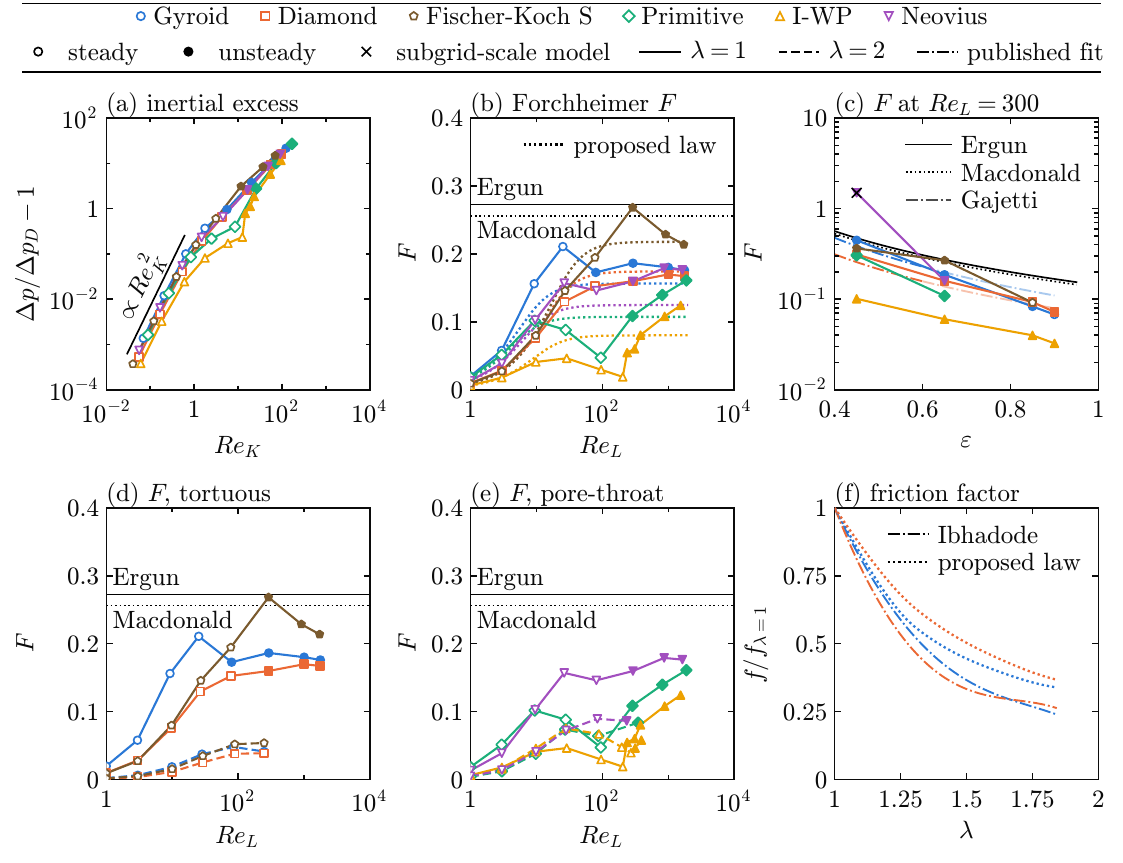}
\caption{Inertial drag of the six networks. (a) Inertial part of the pressure drop, $\Delta p/\Delta p_D-1$, against the permeability Reynolds number $Re_K$ for the cubic cells at porosity 0.65, with flow along $x$. The straight line has slope 2 (cubic law). (b) Forchheimer coefficient $F=(\Delta p/\Delta p_D-1)/Re_K$ of the same cells against the cell Reynolds number $Re_L$, with the values of the Ergun and Macdonald laws at this porosity (horizontal lines). Dotted lines in the family colours are the proposed two-number drag law (\ref{eq:twonumber}) of \S\,\ref{sec:twonumber}, with constants fitted without the family shown. (c) $F$ at $Re_L=300$ against porosity, with the Ergun and Macdonald laws, $F\propto\varepsilon^{-3/2}$ (black), and the fits of \citet{Gajetti2025} for the Gyroid and Diamond (dash-dot lines in the family colours, pale outside their fitted range $\varepsilon\le0.6$). (d, e) $F$ against $Re_L$ at porosity 0.65 for cells stretched to $\lambda=2$ with flow along the stretch (dashed lines) and for the cubic cells of (b) (solid lines), for the tortuous networks (d) and the pore--throat networks (e). The horizontal lines are the Ergun and Macdonald laws as in (b). (f) Friction factor $f$ of stretched Gyroid and Diamond sheets relative to that of the cubic cell, at a hydraulic-diameter Reynolds number of 300, from the fits of \citet{Ibhadode2024} (dash-dot lines) and from the proposed two-number drag law with constants fitted without the family shown (dotted lines). In (a--e), open symbols mark steady flow and filled symbols statistically stationary unsteady flow. Crosses mark runs with a subgrid-scale model, which they needed to stay stable, also when repeated on a finer grid (\S\,\ref{sec:held}).}%
\label{fig:inertia}
\end{figure}

This section describes the extra drag of the six networks from its onset to $Re_L$ of about 2000 in terms of the coefficient $F$ of \eqref{eq:forch}, which measures the inertial loss relative to the kinetic energy carried through a cell. The simulations cover 368 pairs of lattice and flow direction, with porosities from 0.35 to 0.90 and stretches from 0.5 to 2, and 61 of these pairs reach $Re_L$ above 1500. The six families are compared in the cubic cells at porosity 0.65 (figure~\ref{fig:inertia}).

\subsection{Weak and strong inertia}\label{sec:held-drag}

At weak inertia, the excess $\Delta p/\Delta p_D-1$ grows as $Re_K^2$, which is the cubic correction to Darcy's law that a spatially periodic medium must show. A first-order correction would change sign with the flow direction and must therefore vanish \citep{MeiAuriault1991,Firdaouss1997}. All six networks follow this law, with local slopes close to 2 at $Re_L$ of 1 to 3 (figure~\ref{fig:inertia}(a)). The coefficient $A$ falls from 0.28 for the Gyroid to 0.10 for the I-WP and is not ordered by the tortuosity, since the Diamond, the most tortuous network, lies below the Primitive, the Neovius and the Fischer--Koch~S. Weak inertia measures the combined distortion of the Stokes flow by convective acceleration at the turns and at the contractions, so that neither the path length nor the throat alone ranks it. In two-dimensional arrays, the two contributions have been separated as the curvature of the streamlines and the change of kinetic energy along them \citep{Agnaou2017}.

\begin{figure}
\centering
\includegraphics[width=\textwidth]{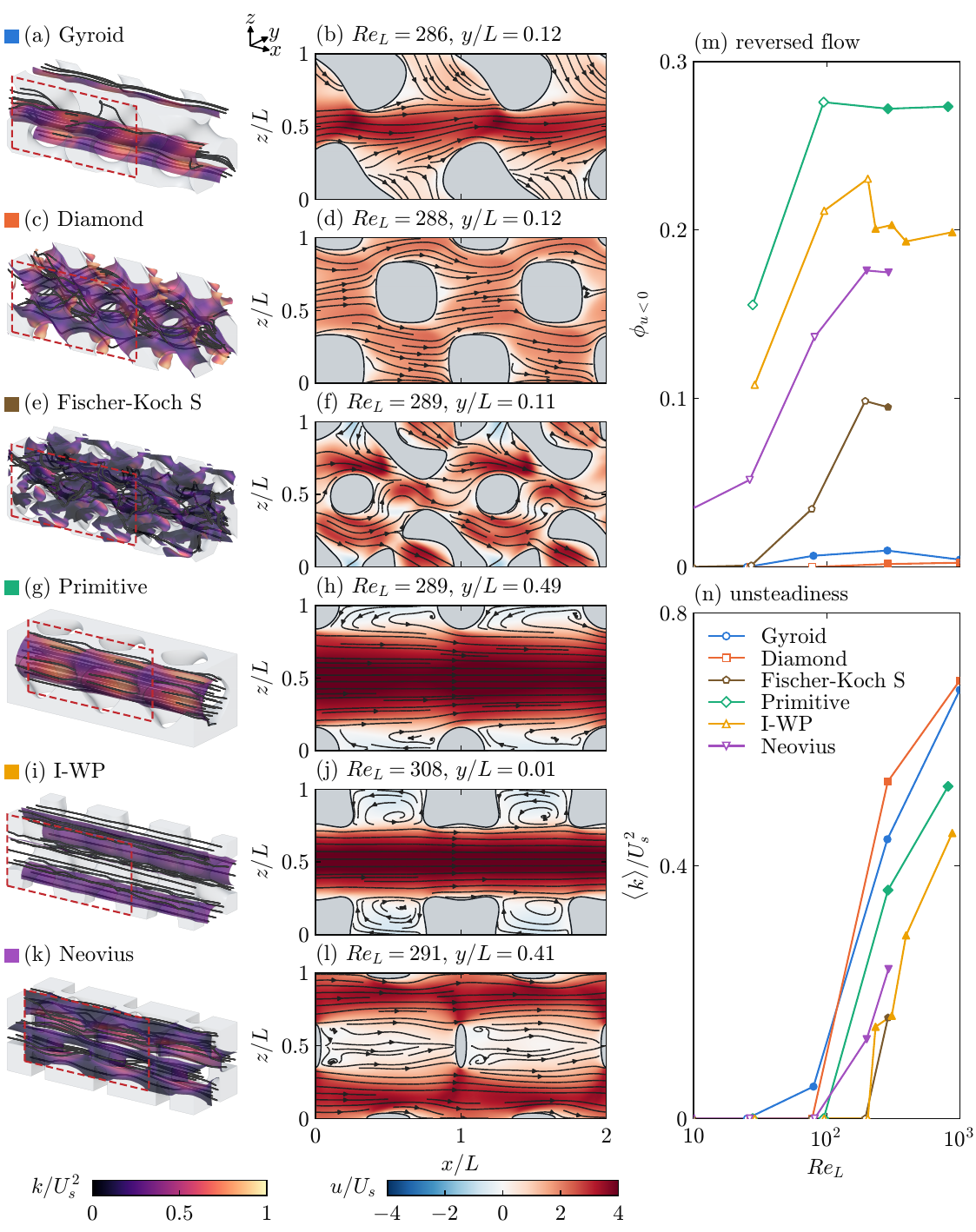}
\caption{Mean flow of the six networks at $Re_L\approx300$, porosity 0.65 and flow along $x$, tortuous networks in the upper three rows. (a, c, e, g, i, k) Three cells with the solid semi-transparent, the jet cores (isosurface $u=0.6\,u_{max}$ of the mean streamwise velocity, coloured by the turbulent kinetic energy $k/U_s^2$) and the mean streamlines that cross all three cells. The dashed red outline marks the section shown beside it. (b, d, f, h, j, l) Streamwise section through the most open $y$ plane over two cells, coloured by $u/U_s$ (blue marks reversed flow), with in-plane streamlines of $(u,w)$; walls from the exact level set, which the voxel walls match in 99.9\,\% of the voxels. The colour scale saturates in the jet cores of every network but the Diamond. (m) Reversed-flow fraction of the pore volume, $\phi_{u<0}$, and (n) mean turbulent kinetic energy $\langle k\rangle/U_s^2$ against $Re_L$; open symbols mark steady flow and filled symbols unsteady flow ($\langle k\rangle>10^{-3}U_s^2$). All fields are phase averaged over one cell; the boxes hold three cells in each direction (four for the Primitive, five for the I-WP and two for the Fischer--Koch~S).}%
\label{fig:inertialflow}
\end{figure}

Beyond this regime, the Gyroid and Diamond reach an almost constant Forchheimer coefficient early. In the Gyroid, $F$ remains between 0.17 and 0.21 from $Re_L=25$ to 1800, through the onset of unsteadiness. The Diamond reaches a slightly lower plateau by $Re_L\approx80$ (figure~\ref{fig:inertia}(b)). A packed bed, in which every grain turns the flow and the inertial loss is distributed over the whole pore space, behaves in the same way \citep{Ergun1952,Macdonald1979}, and so does a sheet Gyroid measured in water \citep{Kim2026}. The velocity fields support this comparison (figure~\ref{fig:inertialflow}(a--d)). The mean flow follows the channels without marked separation, and reversed flow fills less than 1\,\% of the pore volume at every $Re_L$ (figure~\ref{fig:inertialflow}(m)). The loss is therefore associated with the continuous turning of \S\,{S4.2.2} along the whole path, and it scales with $U^2$ once viscous stresses no longer balance the turning.

The Fischer--Koch~S, the third tortuous network, shows no minimum of $F$ either, but its finer channels retain part of the viscous resistance to higher $Re_L$. Its $F$ rises to 0.27 near $Re_L=290$ before settling near 0.21. Over the same range, its flow separates behind the thin walls while it is still steady, and the reversed flow grows to a tenth of the pore volume at $Re_L\approx195$ (figure~\ref{fig:inertialflow}(e),\,f,\,m). The form drag of these separation bubbles adds to the loss of turning, which is consistent with the rise of $F$ at Reynolds numbers at which the Gyroid and Diamond have already reached their plateau.

The pore--throat networks behave differently. In the Primitive, $F$ first rises, then falls to less than half its peak near $Re_L=95$, and increases again once the flow becomes unsteady. The I-WP shows the same variation at lower values, with its minimum near $Re_L=200$ (figure~\ref{fig:inertia}(b)). While $F$ falls, the chambers fill with recirculating fluid, which occupies more than a fifth of the pore volume of both networks at $Re_L\approx95$ (figure~\ref{fig:inertialflow}(m)). The through-flow is confined to a jet that runs from one throat across the chamber into the next. Near the minimum of $F$ this jet is steady, at $Re_L\approx95$ in the Primitive and $205$ in the I-WP, and its peak velocity is 3.5 and 3.3 times the mean pore speed. The surrounding recirculation is thought to limit the spreading of the jet, so that the pressure drop grows more slowly than $U^2$. A similar channelling has been reported for flow along a lattice axis of ordered cylinder arrays \citep{KochLadd1997}. At $Re_L\approx300$ the jets are unsteady. Their mean, which figure~\ref{fig:inertialflow}(g--j) shows, still crosses the chambers, but its peak has fallen to 2.8 times the mean pore speed in both networks, and $F$ rises again. The minimum of $F$ is therefore interpreted as the end of the range in which a steady jet bypasses the chambers.

Published measurements show the same contrast between the networks. \citet{Kim2026} measured a rise of the friction factor after a minimum in an I-WP and in a sheet Primitive, and suspected large flow structures in the straight open passages as its cause. In heated sheets, the friction factor rises with the flow rate in the I-WP and Primitive and falls in the Gyroid, Diamond and Fischer--Koch~S \citep{Tang2023}. The present fields are consistent with this interpretation, since the jets are steady near the minimum of $F$ and unsteady during the rise.

The Neovius, the third pore--throat network, shows no minimum, and its $F$ remains between 0.15 and 0.18 from $Re_L\approx80$ to 1600. Its chambers are almost closed and joined by necks a quarter of a cell wide (\S\,\ref{sec:measures}). They fill with recirculation more slowly than those of the Primitive, reaching only 14\,\% of the pore volume at $Re_L\approx80$ (figure~\ref{fig:inertialflow}(k--m)), and the flow becomes unsteady between $Re_L\approx80$ and 240, before the chambers have filled. A range of $Re_L$ in which a steady jet bypasses the chambers and lowers the loss, as in the Primitive, is therefore absent.

Unsteadiness begins at the lowest Reynolds number in the Gyroid, between $Re_L=25$ and 80, and between $Re_L\approx80$ and 290 in the other five networks. The onset in the I-WP is bracketed most closely, between 200 and 240 (figure~\ref{fig:inertialflow}(n)). In a printed Diamond, magnetic resonance imaging found steady flow at $Re_L\approx97$ and unsteady flow at $Re_L\approx146$ \citep{Clarke2023}, and the Diamond simulated here is also steady near $Re_L=100$. In longer companion runs, a steady I-WP state near $Re_L=300$ gave way to unsteady flow of higher drag after some twenty flow-through times $L/U$. The present data do not contain such a late transition near this Reynolds number, because every I-WP run that ended steady lasted at least 40 flow-through times and every run near $Re_L=300$ ended unsteady. In an ordered medium, the onset depends on the number of cells in the computational box \citep{Agnaou2016}, and the values given here therefore apply to the boxes of two to five cells in each direction used in this work.

At porosity 0.65, the values of $F$ in the six networks approach each other as the flow rate increases. The largest and the smallest value differ by a factor of more than four at $Re_L\approx300$, but by less than a factor of two at $Re_L\approx2000$, where $F$ ranges from 0.12 for the I-WP to 0.21 for the Fischer--Koch~S. The main change occurs in the pore--throat networks. At $Re_L\approx850$, recirculating fluid still occupies 20\,\% of the pore volume in the I-WP and 27\,\% in the Primitive, but the jets mix with it more strongly, and their peak velocity has fallen to 2.3 and 2.6 times the mean pore speed. The jets thus retain less of their momentum, and the loss approaches that of the tortuous networks. This mixing does not require fully developed turbulence, since an inertial range was measured in a printed Diamond only at a Reynolds number near 2000 \citep{Clarke2026}. At $Re_L\approx2000$, the porosity has a stronger influence on $F$ than the architecture. As the porosity decreases from 0.90 to 0.45, $F$ rises by a factor of four to eight in the Gyroid, Diamond and I-WP, whereas the networks differ by less than a factor of two at porosities of 0.65 and 0.90. The Neovius at porosity 0.45 is an exception, because its narrow necks raise $F$ to 1.5, more than twice the value of any other network.

\subsection{Stretched cells}\label{sec:held-stretch}

A stretch along the flow reduces the inertial loss most in the tortuous networks (figure~\ref{fig:inertia}(d)), because the channels of the Gyroid, Diamond and Fischer--Koch~S turn more gradually in a longer cell (\S\,{S4.4.1}). At porosity 0.65 and $\lambda=2$, their $F$ along the stretch is about a quarter of its cubic value at $Re_L\approx100$ and about a fifth at $Re_L\approx300$, and the flow in these stretched cells is still steady at $Re_L\approx250$. In the pore--throat networks, the stretch retains the throats and the jets between them (figure~\ref{fig:inertia}(e)), and its effect depends on the Reynolds number. At $Re_L\approx100$, $F$ rises to 1.4 times its cubic value in the Primitive and to 2.3 times in the I-WP, whereas at $Re_L\approx300$ it falls to about three quarters in both. In the Neovius, $F$ falls at both Reynolds numbers, to 0.61 and 0.54 of its cubic value. At porosity 0.45, where the flow in this network winds from chamber to chamber, $F$ falls to about a third at $Re_L\approx300$.

The same trend is found in the friction factors that \citet{Ibhadode2024} computed for stretched Gyroid and Diamond sheets at hydraulic-diameter Reynolds numbers of 100 to 500, which fall by 65 to 80\,\% when the cell is lengthened to 2.5 times its width. When each side of a sheet is treated as one network of half the porosity, the two-number drag law of \S\,\ref{sec:twonumber} gives a decrease of 59 to 68\,\% (figure~\ref{fig:inertia}(f)). The law thus reproduces most of the reduction but underestimates it, probably because the stretch enters only through $K$ and the onset coefficient, whereas the line-of-sight share remains almost unchanged (\S\,\ref{sec:limits}). The predicted friction factors themselves are lower than the published ones by 28 to 55\,\% for the Gyroid, and lie between 27\,\% below and 32\,\% above them for the Diamond. The two configurations also differ, because the published samples are one cell wide and at most three cells long, whereas the present lattices are periodic.

The shorter path accounts for only part of the reduction. In creeping flow, it gives about a third of the gain in permeability for the Gyroid and two fifths for the Diamond. The remainder is associated with the smaller surface area per volume, the higher porosity of the longer cells in that series of sheets, whose solid fraction falls with the stretch, and the shape of the channels.

\subsection{Comparison with packed-bed laws}\label{sec:held-ergun}

In the form \eqref{eq:forch}, the packed-bed laws of \citet{Ergun1952} and \citet{Macdonald1979} read $F=1.75/(150^{1/2}\varepsilon^{3/2})$ and $F=1.8/(180^{1/2}\varepsilon^{3/2})$. The Macdonald values are 6\,\% below those of Ergun. In the cubic cells, the Ergun law overpredicts $F$ in five of the six networks at $Re_L\approx300$ (figure~\ref{fig:inertia}(c)). The Ergun value is 1.5 to 2.5 times the computed one for the Gyroid, Diamond and Primitive, except in the tightest Gyroid, where the two nearly agree. The corresponding factor is 1.0 to 2.0 for the Fischer--Koch~S and about five for the I-WP. In the Neovius, the Ergun value is 1.7 times $F$ at porosity 0.65, but at porosity 0.45, where the necks are about a seventh of the cell wide, $F$ is three times the Ergun value. Among the cubic cells, this is the only case in which the inertial loss exceeds that of a packed bed. When the stretched cells are included, $F$ lies above the Ergun value in 76 of 284 pairs of lattice and flow direction near $Re_L=300$, mostly at porosities below 0.6 or in cells compressed along the flow.

Ergun's law contains neither the turning nor the straight passages that cause these differences. The computed $F$ of the Gyroid and Diamond falls as $\varepsilon^{-3.1}$ and $\varepsilon^{-2.3}$ between porosities of 0.65 and 0.90, faster than $\varepsilon^{-3/2}$, because these networks straighten as they open (\S\,{S4.3.1}) and the loss of turning falls with the tortuosity. The I-WP, whose channels are already straight, stays closer to Ergun's exponent ($\varepsilon^{-1.8}$) at about a fifth of its level. The fits of \citet{Gajetti2025}, made for the Gyroid and Diamond at $\varepsilon\le0.6$, lie 14 and 18\,\% below the present values at porosity 0.45. For the Diamond they hold within 14\,\% from porosity 0.65 to 0.90, whereas for the Gyroid they increasingly overpredict $F$ outside their range. The porosity and the permeability alone therefore do not determine the inertial drag of these lattices, and a general law also needs a measure of the pore shape, which \S\,\ref{sec:twonumber} introduces.
\section{The two-number drag law}\label{sec:twonumber}

\subsection{Scaling argument}\label{sec:scaling}

At strong inertia, the extra drag depends on how the fluid loses its momentum. Fluid whose path meets a wall is turned there and loses the momentum that it carries along the force, whereas fluid with a straight path through the pores can retain much of it from cell to cell. The pressure gradient must supply the lost momentum again, so that, at the same flow rate, a medium that turns most of the fluid in every cell needs a larger pressure drop than one that lets it pass. Two limits illustrate this. In a straight duct, every path along the flow is open, and fully developed laminar flow has no inertial drag at any Reynolds number. In a medium without straight paths, all of the fluid is turned within a short distance, and its momentum is lost and restored again and again. The hypothesis of this section is that a porous medium lies between these two limits, and that its drag at strong inertia decreases as the share of the pore space with open straight paths increases. The six cubic lattices at porosity 0.65 show this tendency at $Re_L\approx300$. In the tortuous networks, where this share is at most 0.30, $F$ lies between 0.16 and 0.27, whereas in the pore--throat networks, where the share is 0.43 to 0.52, $F$ lies between 0.06 and 0.16. The hypothesis concerns the integrated resistance and not the place of the loss. At $Re_L=300$ and porosity 0.65, the straight lanes of the Primitive and I-WP fill about half of the pore space and carry 97 and 99\,\% of the forward momentum of the mean flow, but they also contain 53 and 62\,\% of the extra dissipation, which is 1.2 and 1.5 times as much per unit volume as outside the lanes. 

\begin{figure}
\centering
\includegraphics[width=\textwidth]{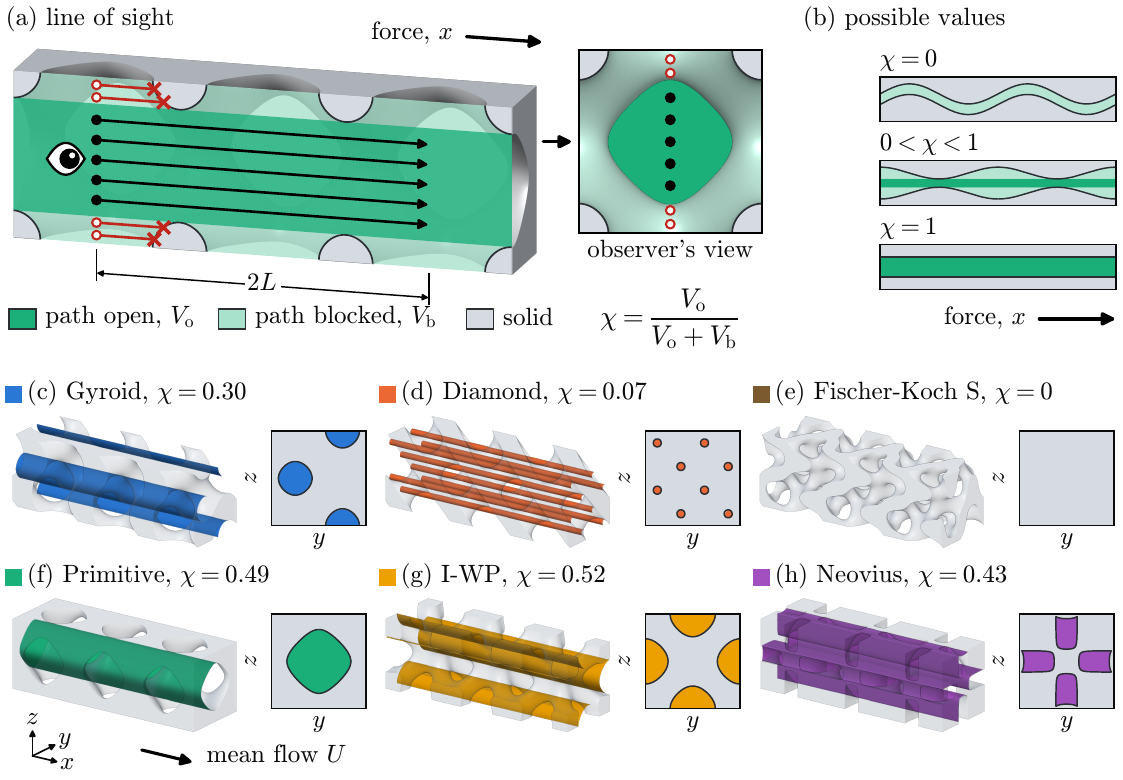}
\caption{The line-of-sight share $\chi$. (a) Its definition, shown for three cells of the Primitive at porosity 0.65, cut open at $y=L/2$. Paths along the force start at nine points of the plane $x=L/2$. The black ones stay in the fluid over the length $2L$, and the red ones end at the wall (crosses). Right, the view of an observer in this plane who looks along the force, with the same nine points. $V_\mathrm{o}$ and $V_\mathrm{b}$ are the pore volumes with an open and a blocked path. (b) Sketches of a winding channel, a channel of varying width and a straight duct. (c--h) The six lattices at porosity 0.65, with the mean flow along $x$. Left, the solid of three cells drawn as glass and, in the colour of the family, the lanes in which a straight path along $x$ never meets the solid. Right, the same cell seen along $x$, with the lanes in colour and the rest of the cell edge $L$ in grey. The share $\chi$ is the volume of the lanes divided by the pore volume. The Fischer--Koch~S has no such lane. Surfaces and lanes come from the exact equation (\ref{eq:levelsets}).}%
\label{fig:lineofsight}
\end{figure}

The share of open straight paths is a property of the pore geometry alone. To measure it, a straight line of length $2L$ is drawn along the force from every point of the pore space (figure~\ref{fig:lineofsight}(a)). If the whole line stays in the fluid, an observer at this point who looks along the force sees an open passage, and the point is counted. If the line meets the solid on its way, the point is not counted. With $V_\mathrm{o}$ the volume of all points whose path is open and $V_\mathrm{b}$ that of all points whose path is blocked, the line-of-sight share is $\chi=V_\mathrm{o}/(V_\mathrm{o}+V_\mathrm{b})$, where the sum is the pore volume. The length $2L$ is chosen because no lattice cell of this study is longer than $2L$ along the force. A path that is open over this length is therefore open through the whole periodic lattice, and the counted points fill straight lanes that pass through all cells. In the Primitive at porosity 0.65, for example, these lanes cover 32\,\% of the cross-section of the cell, while the pore space takes up 65\,\% of its volume, which gives $\chi=0.49$. The share is zero in a winding channel in which every straight line ends at a wall, and one in a straight duct (figure~\ref{fig:lineofsight}(b)). It requires no flow solution, and in an anisotropic medium it depends on the direction of the force.

The inertial loss is assumed to scale with the remaining share $1-\chi$, the part of the pore space in which every straight path along the force is blocked. Computed flows in single ducts of varying width support this argument, since at high Reynolds number the streamlines straighten there and the excess drag grows more slowly than linearly \citep{BalhoffWheeler2009}.

The six lattices cover a wide range of this number (figure~\ref{fig:lineofsight}). The Fischer--Koch~S and the Diamond offer no straight lanes or only thin ones, whereas in the Primitive, I-WP and Neovius straight lanes fill about half of the pore space. The Gyroid lies between them, because the axis of each helix remains open.

Equation (\ref{eq:scaling}) for strong inertia follows from three steps. The first sets the velocity scale, which is known from the onset. At weak inertia, the excess drag is $x^2$ with $x=A^{1/2}Re_K$, which by (\ref{eq:exact}) is the squared departure of the velocity gradients from those of the Stokes flow. When $x$ is of order one, the departure is as large as the Stokes flow itself. The number $x$ is thus the flow rate relative to the one at which inertia reshapes the flow, and it makes different media comparable.

The second step concerns the growth of the loss beyond this point. The places where the flow turns, separates and expands are set mainly by the pore walls, and the flow pattern is therefore assumed to change only slowly with the flow rate. As in a sudden expansion of a pipe, the flow then loses a nearly constant fraction of its kinetic energy in each cell, and the inertial part of the pressure gradient grows as $\rho U^2$. The Darcy part grows only as $\mu U/K$. Their ratio is the excess drag, which hence grows in proportion to $U$ and to $x$. The simulations support this step. When the excess is written as a power of $U$, the median exponent is 2.0 between $Re_L$ of 1 and 3, 1.1 between about 30 and 300, and 1.0 between about 1000 and 2000. In the fastest range, it is 0.9 in the tortuous and 1.1 in the pore--throat networks, so that the linear growth is a close approximation and not an exact result.

\begin{figure}
\centering
\includegraphics[width=\textwidth]{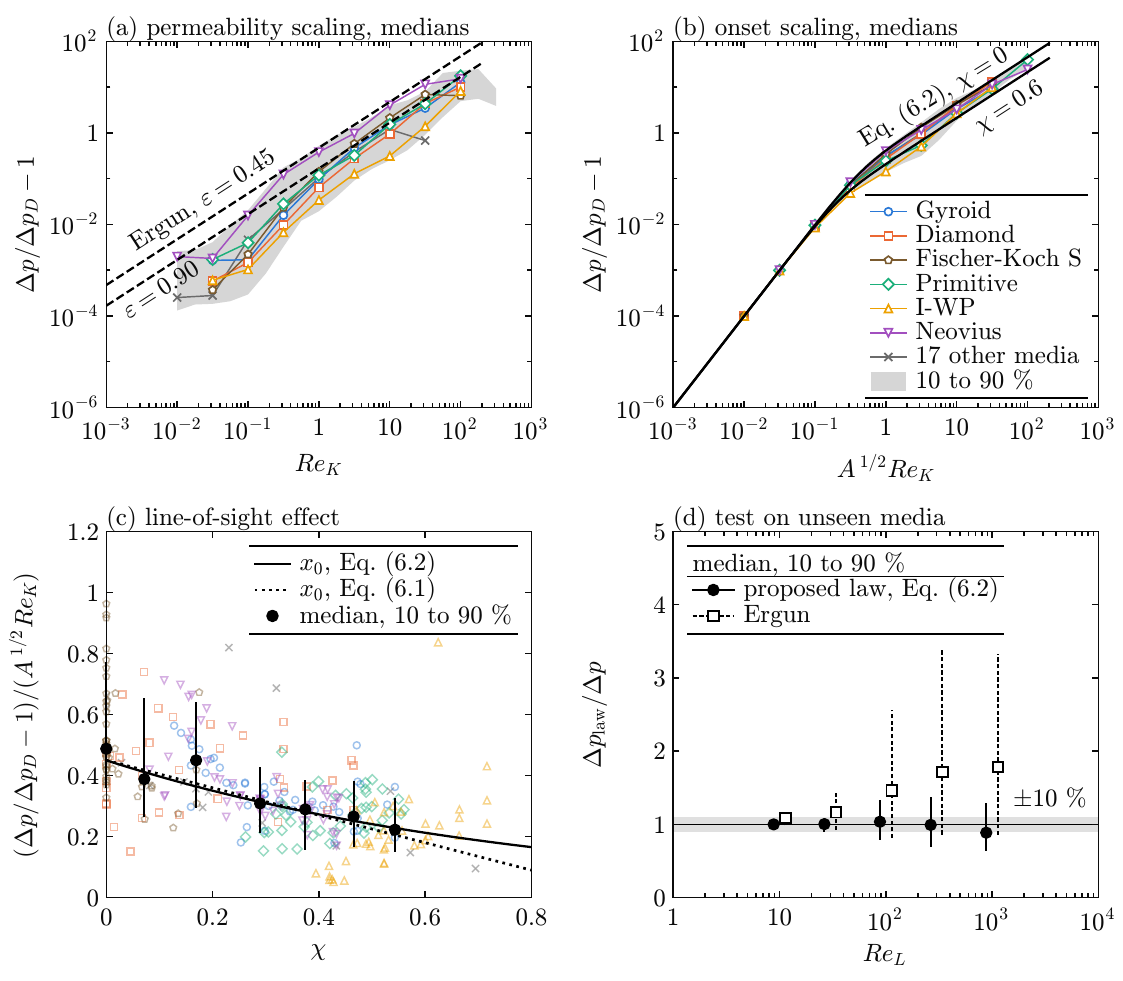}
\caption{Two-number drag law for the six networks and 17 other media (\S\,\ref{sec:media}). (a) Excess pressure drop against the permeability Reynolds number $Re_K$ for all runs, with the Ergun law at porosities 0.45 and 0.90 (dashed). Symbols are medians of each family and of the other media over half a decade of $Re_K$, and the grey area spans the 10th to the 90th percentile of all runs. Within each interval, the values are referred to its centre with the local power law. (b) The same medians and range against $x=A^{1/2}Re_K$, with law (\ref{eq:twonumber}) at two values of the line-of-sight share $\chi$. (c) Slope of the linear regime, the mean of $(\Delta p/\Delta p_D-1)/x$ over the runs of each geometry and direction with $x>5$, against $\chi$. Pale symbols are the single geometries and directions in the symbols of (b), and black circles are medians over intervals of $\chi$ with bars from the 10th to the 90th percentile. The solid line is $x_0$ from the fit to all media, and the dotted line is the scaling (\ref{eq:scaling}) with one constant. (d) Pressure drop of the proposed two-number drag law relative to the simulation in five ranges of $Re_L$. Each family or medium is predicted with constants fitted to all the others. Symbols are medians, bars span the 10th to the 90th percentile, and the grey band marks $\pm10\,\%$.}%
\label{fig:draglaw}
\end{figure}

The third step sets the size of the loss. By the hypothesis above, fluid in the straight lanes retains much of its momentum from cell to cell, and the integrated loss is taken as proportional to the remaining share $1-\chi$. The three steps together give $\Delta p/\Delta p_D-1\approx x_0\,x$ with
\begin{equation}
x_0=a\,(1-\chi).
\label{eq:scaling}
\end{equation}
The factor $a$ collects what the argument does not resolve, such as the fraction of the kinetic energy that is lost in each turn, and is assumed to be the same for all media. For the Forchheimer coefficient, (\ref{eq:scaling}) means $F\approx a\,(1-\chi)A^{1/2}$, so that the drag at strong inertia follows from the onset coefficient and the geometry. Both factors are needed. In the 586 runs with $x\geq3$, the 90th percentile of $F$ is 13 times the 10th. This ratio falls to 3.7 when $F$ is divided by $A^{1/2}$, and to 2.8 when it is also divided by $1-\chi$. The slope $x_0$ falls with $\chi$ in lattices, sphere arrays, packs and foams alike (figure~\ref{fig:draglaw}(c)). Its median is 0.44 in media with $\chi$ below 0.1 and 0.22 in those with $\chi$ above 0.5, close to the values 0.45 and 0.20 that (\ref{eq:scaling}) gives with $a=0.45$. These runs also belong to the data from which $a$ is fitted, and the test on unseen media follows in \S\,\ref{sec:lawtest}. The share $\chi$ is thus used as a geometric predictor of the integrated resistance. A share weighted with the Stokes flow does not predict the drag better (\S\,{S6} of the supplementary material).

\subsection{The law}\label{sec:thelaw}

The two limits are joined in one expression, called the two-number drag law,
\begin{equation}
\frac{\Delta p}{\Delta p_D}-1=\frac{x^2}{\left[1+(x/x_0)^{2}\right]^{1/2}},\qquad x=A^{1/2}Re_K,\qquad x_0=a\,\mathrm{e}^{-k\chi}.
\label{eq:twonumber}
\end{equation}
Its two numbers are the onset coefficient $A$ and the line-of-sight share $\chi$, and a medium enters only through them. The force acts along an axis of the cell or box, and in an anisotropic medium all quantities of the law refer to the components along this axis. The two constants, $a=0.45$ and $k=1.25$, were fitted once to all media, before the 273 pairs of the blind test in \S\,\ref{sec:onset} had their runs at low $Re_L$. A new fit that includes these runs gives 0.44 and 1.27, and the first values are therefore retained. The exponential is an empirical form that follows (\ref{eq:scaling}) closely. It differs from $1-\chi$ by at most 7\,\% up to $\chi=0.5$ and remains finite when $\chi$ approaches one. The one-constant form (\ref{eq:scaling}) predicts unseen media equally well (\S\,\ref{sec:lawtest}), and each form is the more accurate in about half of the 23 families and media. The exponent 2 is the rounded result of a free fit, and any value between 1.5 and 3 performs almost equally well. The error is also insensitive to the length of the straight path, since any length between $L$ and $8L$ gives the same error within 0.2 percentage points. This is expected in a periodic medium, where a path that is clear for one cell is nearly always clear for all.

The constants minimise the difference between the logarithms of the predicted and computed excess drag in a robust norm that limits the influence of outliers (soft $L_1$ with a scale of 0.2). Every pair of geometry and flow direction has the same total weight, whatever its number of runs, and flagged runs are left out. The fit uses all Reynolds numbers, but the errors are quoted for $Re_L>27$, because at lower speeds the excess is so small that Darcy's law alone would appear accurate.

Written for the Forchheimer coefficient, the law is $F=A\,Re_K/[1+(x/x_0)^2]^{1/2}$, which rises with the flow rate towards the limit $x_0A^{1/2}$ and can never fall. The law therefore represents the overall growth of the drag, but not the fall and recovery of $F$ in the Primitive and the I-WP (dotted lines in figure~\ref{fig:inertia}(b)).

Plotted against $Re_K$, the excess drag of the media scatters over three decades at weak inertia (figure~\ref{fig:draglaw}(a)). Plotted against $A^{1/2}Re_K$, it falls on one curve up to $x\approx0.3$ and then spreads with $\chi$ (figure~\ref{fig:draglaw}(b,c)). Parts of this behaviour are known. A Reynolds number built from the Stokes flow orders the onset of inertia \citep{Pauthenet2018}, and in a microlattice the friction is lowest along the widest straight passages \citep{Roper2013}. Straight passages were also suspected to lower the drag of printed lattices \citep{Kim2026}. Existing laws for all regimes of inertia fit two constants to a single two-dimensional medium \citep{Sivanesapillai2014}, or three constants to each medium \citep{Arthur2024,SinghSharifabad2026}. The present law combines these observations with one pair of constants for all media, and for the TPMS lattices $A$ and $\chi$ follow from creeping flow and geometry alone.

\subsection{Test on unseen media and rival laws}\label{sec:lawtest}

The law was tested on media that were not used to fit its constants, by predicting each TPMS family and each other medium with a fit to all the others. The runs that remain flagged in appendix~\ref{app:uncertain} were left out. Over 1130 runs at $Re_L$ above 27, the median error of the total drag is 10\,\%, compared with 47\,\% for the law of \citet{Ergun1952}, and nine runs in ten lie within 37\,\%, compared with 199\,\% (figure~\ref{fig:draglaw}(d)). In this test, $A$ comes from inertial runs at low speed, at $Re_L$ of 1 and 3 in the lattices and at $Re_L\approx1$ in the other media. When the TPMS lattices take $A$ from creeping flow instead, their median error over 988 runs remains 11\,\%, and nine runs in ten lie within 38\,\%. The Darcy value is that of the simulated cell in both cases. The inertial drag of these lattices is thus predicted, within this accuracy, from their geometry and creeping flow, without an inertial run of the family concerned. Over the same 1130 runs of all media, with $A$ from the runs at low speed, the error is larger when it is referred to the extra drag alone, 26\,\% in the median and 103\,\% for one run in ten. The comparison with the Ergun law does not depend on runs outside its range. In 82\,\% of the 1130 runs, the Reynolds number of the Ergun law, with the grain size that gives the computed permeability, lies below 500, the limit up to which the law is accurate in packed beds of spheres \citep{Erdim2015}. In these runs, the median errors are 9\,\% for the two-number law and 42\,\% for the Ergun law. When the constants are fitted to the lattices only, the total drag of the seventeen other media is predicted with a median error of 4\,\%, and nine runs in ten lie within 28\,\%. The law makes no distinction between steady and unsteady flow. In the lattices, its median error is 7\,\% in the steady runs and 16\,\% in the unsteady ones. This difference reflects mainly the higher Reynolds number of the unsteady runs, because between $Re_L$ of 170 and 400 the error is 17\,\% in steady and 16\,\% in unsteady flow. At $Re_L$ of 1000 and 2000, the median error is 21\,\% and the law is 11\,\% too low in the median. Most of these runs are LES, whose subgrid-scale model itself lowers the inertial drag (table~\ref{tab:accuracy}), so that the law may underpredict the drag further there. The constants are only weakly sensitive to this model, since a fit without these runs gives 0.44 and 1.34 and changes the median error by less than 0.5 percentage points (\S\,{S6} of the supplementary material).

A stricter test uses no inertial run at all and keeps both constants fixed at $a=0.45$ and $k=1.25$. For ten further cells of the six networks, with porosities between 0.40 and 0.71 and stretches between 0.60 and 1.55, the pressure drop at $Re_L$ between 30 and 300 was predicted from two creeping-flow solutions and the line-of-sight share, and the predictions were stored before the first of these cells was simulated. Over the 19 runs, the median error is 7\,\%, compared with 35\,\% for the Ergun law. The largest error of the law is $+49$\,\%, in the Primitive at porosity 0.50 near $Re_L=130$, while the Ergun law differs by up to 188\,\%. The error depends on the flow rate. Its median is 4\,\% in the 12 runs at $Re_L$ of about 100 and below, and 24\,\% in the seven faster runs, where the law gives too much drag in the Primitive and I-WP and too little in the other four networks. The Ergun law is closer to the simulation in five of the 19 runs. One run remained stable only with the subgrid-scale model and one exceeded the Mach limit of appendix~\ref{app:uncertain}. Both are included here. The other runs at $Re_L>27$ are also part of the test above.

The packed-bed laws were made for other media, and a Forchheimer law fitted to the same data is a more demanding comparison (table~\ref{tab:rivals}). A single coefficient for all media, which uses the permeability alone, has a median error of 32\,\%, and a power of the porosity lowers this to 28\,\%. The two-number drag law has the same number of constants as the latter and less than half the error. Replacing $A$ by the best power of the porosity brings the error back to 26\,\%, which shows that the gain comes mainly from the creeping flow, through which the shape of the pores enters the law. The share $\chi$ matters most in the pore--throat networks, where the median error rises from 14 to 20\,\% without it. In the tortuous networks it has little effect, and the Diamond is predicted better without it. Over all families and media, it lowers the median error in 16 of 23.

\begin{table}
\centering\footnotesize
\caption{Error of the total drag at $Re_L>27$ for media left out of the fit, in per cent. Median and, in brackets, 90th percentile over the runs. Every law except the last two is fitted to the same data in the same way, with each family or medium left out in turn. The Forchheimer laws are fitted to the runs at $Re_L>27$ only. The Ergun and Macdonald laws keep their published constants.}
\label{tab:rivals}
\begin{tabular}{@{}lcccccc@{}}
\toprule
Law & Constants & All & Tortuous & Pore--throat & Other media \\
\midrule
Two-number drag law (\ref{eq:twonumber}) & 2 & 10 (37) & 9.1 (32) & 14 (42) & 4.1 (27)\\
\quad with $x_0=a(1-\chi)$ & 1 & 10 (36) & 8.6 (32) & 15 (41) & 3.3 (28)\\
\quad with $A$ from creeping flow, lattices only & 2 & -- & 9.4 (33) & 14 (43) & --\\
\quad without $\chi$ & 1 & 13 (46) & 9.7 (35) & 20 (55) & 5.8 (40)\\
\quad with $A=c\,\varepsilon^{m}$ instead of the onset estimate & 4 & 26 (76) & 29 (100) & 29 (64) & 13 (49)\\
Forchheimer, one $F$ for all media & 1 & 32 (115) & 23 (69) & 47 (137) & 13 (73)\\
Forchheimer, $F=c\,\varepsilon^{m}$ & 2 & 28 (72) & 21 (57) & 42 (88) & 19 (63)\\
\citet{Macdonald1979} & -- & 43 (183) & 35 (140) & 72 (198) & 20 (151)\\
\citet{Ergun1952} & -- & 47 (199) & 39 (153) & 80 (213) & 23 (161)\\
\bottomrule
\end{tabular}
\end{table}

The other media show where each number is important. In the ordered arrays of spheres and cubes, whose straight lanes run along the flow, $\chi$ lowers the error of the simple cubic spheres from 30 to 10\,\%, while the Ergun law differs there by a factor of about two. For the spinodoids, the foams with random cells and the metal foam, the error is about 2\,\% or less. The random packs have a median error of 9\,\%, about that of the Ergun law, which was made for them.

Earlier work also predicts inertial drag without an inertial run of the medium. \citet{BalhoffWheeler2009} did so over the whole laminar range for sphere packs and sandstones. They solved the inertial flow in single ducts of varying width, fitted one formula to it with two constants set by the shape of the duct, and represented the real pore space by a network of such ducts. Other approaches estimate only the inertial coefficient, from the permeability alone \citep{Zhou2019}\ or from a regression on two-dimensional grain beds \citep{Pan2026}. The present law requires neither a pore network nor flow in single ducts. The whole excess drag of a TPMS lattice, from its quadratic onset to its nearly linear growth, follows from creeping flow and one straight-path measure. To our knowledge, no earlier law describes the drag of unseen three-dimensional media with two numbers of the pore space.

\subsection{Comparison with two experiments}\label{sec:experiment}

The law was also compared with the pressure drops measured in two independent experiments on printed lattices. In the first, \citet{Kim2026} measured the pressure drop of water in nine printed lattices, namely a Gyroid sheet, a Primitive sheet and the I-WP network, which they call body-centred cubic, each at porosities of 0.55, 0.70 and 0.85. The law was applied to them without any adjustment, with constants fitted to the other families, $A$ from creeping flow and $\chi$ from the geometry. A sheet separates two networks, and each side was treated as one network with half the porosity that carries half of the flow, and thus has half of the superficial velocity and half of the permeability of the sheet.

\begin{figure}
\centering
\includegraphics[width=\textwidth]{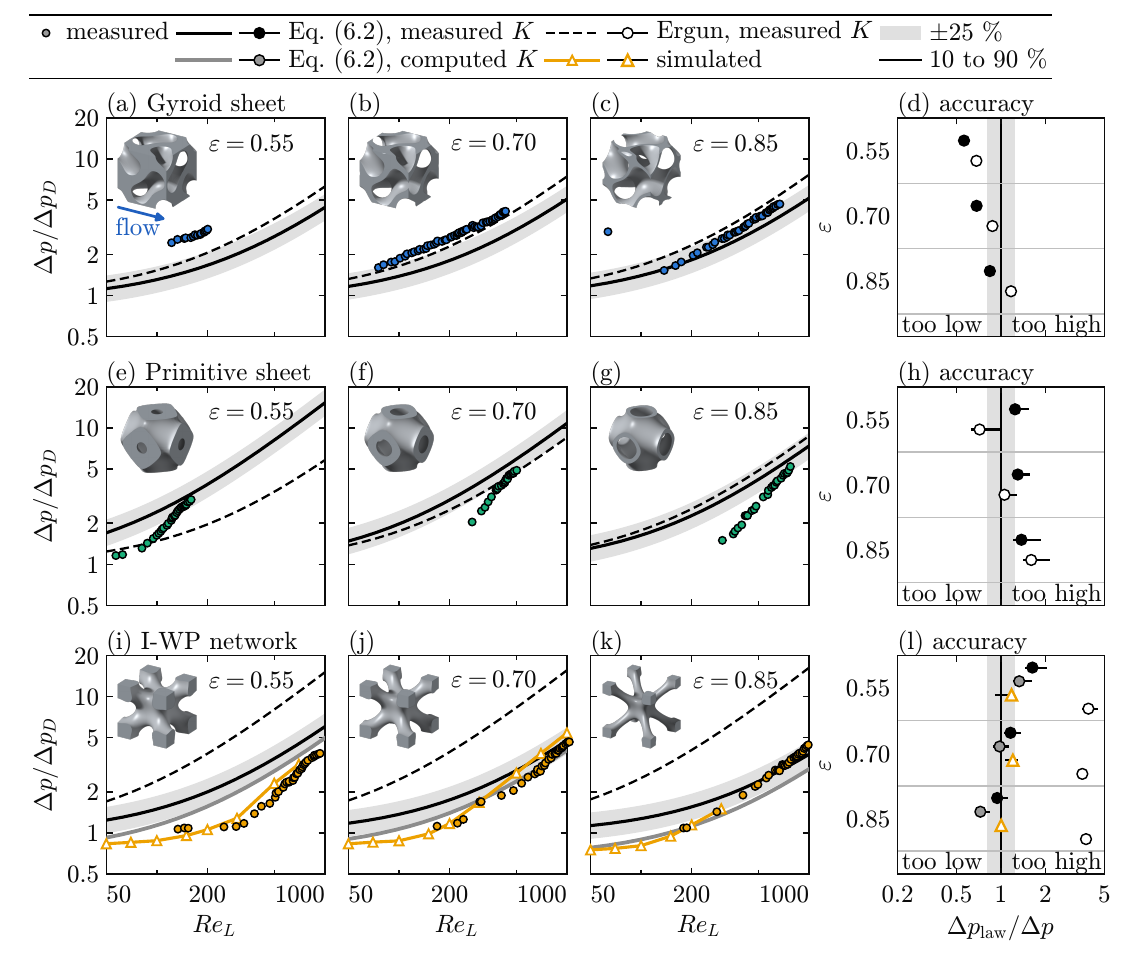}
\caption{Two-number drag law against the nine lattices measured in water by \citet{Kim2026}, with flow along the cell axis $x$. (a--c) Gyroid sheet, (e--g) Primitive sheet and (i--k) I-WP network at porosities $\varepsilon$ of 0.55, 0.70 and 0.85, each with one unit cell of the lattice drawn from its surface equation. The pressure drop $\Delta p$ is divided by the Darcy value $\Delta p_D$ for the measured permeability $K$. Circles are the measurements, read from figure 6(a) of \citet{Kim2026} and for the I-WP at lower $Re_L$ also from their figure 10(c). Solid lines are the proposed two-number drag law (\ref{eq:twonumber}) with the measured $K$ (black, with a band of $\pm25\,\%$) and in (i--k) also with the computed $K$ (grey). Dashed lines are the law of \citet{Ergun1952} with the measured $K$. Triangles are the present simulations of the I-WP, interpolated in (i) between porosities 0.50 and 0.60. (d,h,l) Predicted over measured pressure drop for each porosity. Symbols give the median over all measured points drawn, and horizontal lines the range from the 10th to the 90th percentile. The constants of the law are fitted without the family shown. Water at 20\,$^\circ$C is assumed. At 15 or 25\,$^\circ$C the median error of the law over all points changes by less than three percentage points.}%
\label{fig:experiment}
\end{figure}

The measured permeabilities are lower than the computed ones, by about a quarter to a third in the I-WP and by about a half to three quarters in the sheets. The authors expect that some inertia remained at their lowest speeds, which would lower the measured value. The comparison was therefore made with both permeabilities (figure~\ref{fig:experiment}).

With the permeability from creeping flow, no measured quantity enters the prediction. In the I-WP (figure~\ref{fig:experiment}(i--l)), the law then differs from the measured pressure drop by 23\,\% in the median over the 97 points, whereas the Ergun law with the same permeability is too high by a factor of three. The median error is 9\,\% at porosity 0.70. At porosity 0.85 the law is about a quarter too low, and at porosity 0.55 it is up to 80\,\% too high near $Re_L=300$. This last error is attributed to the law, because the simulations, which have a median difference of 19\,\%, follow the measured points there. Both show a slow rise up to $Re_L\approx300$ and a steeper one above it.

In the two sheets, whose measured permeability is far below the computed one, the same prediction is too low, by 63\,\% in the Gyroid and by 14\,\% in the Primitive. Over the 288 points of all nine lattices, the median error with the computed permeability is 33\,\% for the law and 56\,\% for the Ergun law.

With the measured permeability, the median error over the same points is 29\,\% for the law and 32\,\% for the Ergun law. The law is about 30\,\% too low in the Gyroid sheet (figure~\ref{fig:experiment}(d)) and about 30\,\% too high in the Primitive sheet (figure~\ref{fig:experiment}(h)). In the I-WP its median error is 25\,\%, with 63, 16 and 9\,\% at porosities of 0.55, 0.70 and 0.85, and at the lowest porosity the law is about twice too high near $Re_L=300$. The median error of the Ergun law is 15\,\% in the Gyroid sheet and 33\,\% in the Primitive sheet, and in the I-WP that law is too high by a factor of three to five. The permeability enters twice, through the Darcy value and through $Re_K$. When only the second is computed and the Darcy value remains the measured one, which is a test of sensitivity and not a prediction, the median errors become 11\,\% in the Gyroid sheet, 70\,\% in the Primitive sheet and 37\,\% in the I-WP.

This experiment thus shows a limit of the law. For $Re_L$ from about 60 to 1030, which excludes the onset of inertia, the law predicts the drag of these printed lattices to about 30\,\%, and not to the 10\,\% found for the simulated media. With the measured permeability, it is clearly more accurate than the Ergun law only in the I-WP.

The comparison is affected by differences between the experimental configurations and the periodic media for which the law was developed. The Gyroid and the Primitive of the experiment are sheets, whereas the law was built on networks. The two sides of a sheet have porosities of only 0.28 to 0.43, while no TPMS lattice below 0.35 entered the fit and the law is less accurate below 0.45. The samples stood in a pipe less than two cells wide, whereas the law describes a medium without side walls. The importance of the pipe wall is uncertain. In a square duct two cells wide, a Diamond sheet had a pressure gradient 90\,\% above that of a wide sample \citep{Pagenkopf2026}, but in printed Diamond networks the width of the column had no measurable effect \citep{Hawken2023}. The printed walls also have some roughness, whereas the computed walls follow the design surface in the small steps of the grid. In the same experiments, a rougher metal sample had a much larger pressure drop at high speed than a plastic one of the same design.

These differences do not account for all of the error. Roughness adds drag, so it cannot explain why the law is too high in the Primitive sheet. In the I-WP at porosity 0.55, the simulations follow the experiment and the law does not, and the error there is associated with the steady jets discussed in \S\,\ref{sec:limits}.

The second experiment is closer to the conditions of the law. \citet{Hawken2023} measured the pressure drop of air in printed Diamond networks with a single set of channels, as in this paper. Three of their samples are used here, with measured porosities of 0.44, 0.54 and 0.63, and a fourth sample is left out because it had blocked channels. The constants of the law are those fitted without the Diamond.

\begin{figure}
\centering
\includegraphics[width=\textwidth]{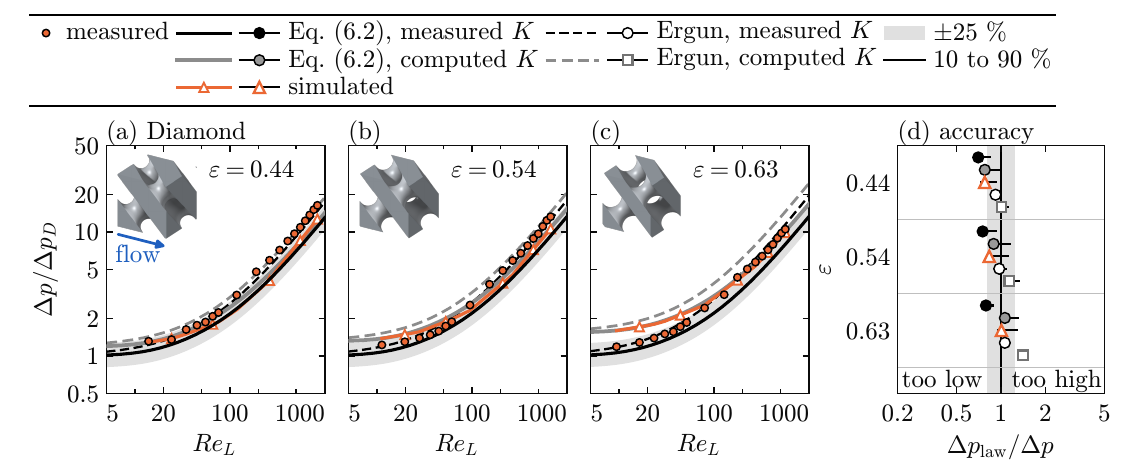}
\caption{Two-number drag law against the Diamond networks measured in air by \citet{Hawken2023}, with flow along the cell axis $x$. The three samples have measured porosities $\varepsilon$ of (a) 0.44, (b) 0.54 and (c) 0.63, and one unit cell of each is drawn from its surface equation. The pressure drop $\Delta p$ is divided by the Darcy value $\Delta p_D$ for the measured permeability $K$. Circles are 54 points read from their figure 10. Solid lines are the proposed two-number drag law (\ref{eq:twonumber}) with the measured $K$ (black, with a band of $\pm25\,\%$) and with the computed $K$ (grey), with constants fitted without the Diamond. Dashed lines are the law of \citet{Ergun1952} with the same two values of $K$. The line with triangles joins the present simulations, interpolated between porosities 0.45 and 0.65 and extrapolated to 0.44 in (a). (d) Predicted over measured pressure drop for each porosity, with the median over the measured points as a symbol and the range from the 10th to the 90th percentile as a horizontal line. The cell lengths of 3.84, 3.14 and 2.53\,mm follow from the surface area and the hydraulic diameter of 2\,mm that they report. Their table 2 lists these lengths in the reverse order.}%
\label{fig:experimentd}
\end{figure}

With the permeability from creeping flow, the median error of the pressure drop is 14\,\% for the law and 17\,\% for the Ergun law (figure~\ref{fig:experimentd}). The error of the law falls from 22 to 8\,\% as the porosity rises, whereas that of the Ergun law rises from 3 to 41\,\% (figure~\ref{fig:experimentd}(d)). The simulations, interpolated in porosity and slightly extrapolated to 0.44, differ from the measured pressure drop by 17\,\% of its value in the median, while the law differs from the simulations by only 4\,\%. Most of the error thus lies between experiment and simulation, and not in the law. One possible cause is the porosity of the samples, which is known to within 0.01 to 0.02, since a change of 0.01 alters the permeability by 6\,\%.

The measured permeability is 1.2 to 1.5 times the computed one, a difference of opposite sign to that in the first experiment. With the measured value, the law is 23\,\% too low in the median, and the Ergun law differs by only 6\,\%. This choice favours the Ergun law, because the measured permeability was obtained by fitting an expression of the same form to the same points.

The median error of the law thus lies between 14 and 33\,\% in the two experiments, depending on the permeability, and the 10\,\% found for the simulated media is not reached.

\subsection{Limits}\label{sec:limits}

The limits of the law can be related to the scaling argument, which assumes that fluid without a straight path loses its momentum once per cell. In the Primitive and the I-WP at $Re_L$ of 100 to 300, this assumption fails. A probable reason is the recirculating fluid in the chambers, which surrounds the jets of figure~\ref{fig:inertialflow} and limits their spreading, so that more of the flow retains its momentum than $\chi$ counts. The law then overpredicts the drag by up to a factor of two. At $Re_L$ above 900 the opposite occurs in the pore--throat networks. The jets are unsteady and spread into the chambers, the straight passage no longer lowers the loss, and the law lies about a quarter too low. The data are then matched better without $\chi$.

The pore arrays with body- and face-centred cells are a third case of low accuracy. Their windows throttle the flow in a way that neither number represents, and the law underpredicts their pressure drop by up to about half. The share $\chi$ also does not change when a cell is stretched along the flow, whereas the drag does. In the I-WP at porosity 0.65 and $x=2$, the scaled drag $F/A^{1/2}$ along the stretched axis is 0.47 at $\lambda=0.5$ and 0.19 at $\lambda=2$, a factor of 2.5, although the law gives one value for both. The distance between the throats, their cross-section and the velocity gradients all change with the stretch, and $A$ and $\chi$ together do not represent this change completely. Below porosity 0.45, the median error in the lattices is 16\,\%.

Within these limits, the two-number drag law gives the pressure drop of a medium for which no data at strong inertia exist, from quantities that its slow flow and its geometry determine.
\section{Concluding remarks}\label{sec:conclusions}

This work addressed where in the pores inertial drag arises, and whether it can be predicted before an inertial flow is computed. Both questions were examined in six TPMS networks at porosities from 0.35 to 0.90 and cell Reynolds numbers up to about 2000, and in seventeen classic and random media.

The location of the extra drag follows from an exact relation, known for ducts and applied here to porous media. Over the whole pore space, the extra drag is the viscous dissipation of the change of the mean flow relative to the Stokes flow and of the fluctuations. Locally, a map of this dissipation shows where the flow departs from the Stokes flow, and not the rise of the total dissipation. In the tortuous networks, the extra dissipation is distributed along the channels, because the fluid turns along its whole path. In the pore--throat networks, it is concentrated near the throats, where the fluid accelerates. At weak inertia and a porosity of 0.65, half of it accordingly occupies 17 to 21\,\% of the pore volume in the first group and 5 to 13\,\% in the second. As inertia grows, the contribution of the mean flow moves from the core of the channels to the walls. At a cell Reynolds number of 300, more than half of it lies within a twentieth of the cell length from a wall. The topology of the pore space thus determines where the extra drag arises.

The onset of inertia is a property of the Stokes flow in the given geometry. The coefficient of the weak-inertia drag at a given cell Reynolds number, predicted from two creeping-flow solutions, agrees within 3\,\% in the median with the limit extrapolated from inertial simulations at cell Reynolds numbers of 1 and 3. The 273 cases that were predicted before they were simulated have the same median error. At stronger inertia, the drag also depends on the share of the pore space that offers a straight path along the flow, on which fluid can retain much of its momentum. The two-number drag law combines both properties. For simulated lattices, packs and foams that were not used to fit its constants, it predicts the total drag at cell Reynolds numbers above 27 with a median error of 10\,\%, compared with 47\,\% for the Ergun law. This test takes the onset from simulations at low speed. For the lattices, the error remains 11\,\% when the onset comes from creeping flow alone.

The law was less accurate in two experiments on printed lattices, with median errors between 14 and 33\,\% depending on the permeability used. In water, most of the lattices were sheets in a narrow pipe, which lie outside the conditions for which the law was built, and only the I-WP was predicted clearly better than by the Ergun law. In Diamond networks measured in air, the law followed the simulations closely and both differed from the experiment, while the Ergun law was about as accurate. Within these limits, the inertial drag of a new lattice of the kind tested here can be estimated before any inertial flow is computed or measured. For the seventeen other media, the constants of the law were transferable once the onset was known from one simulation at low speed. All simulated media are periodic and have a uniform structure, whereas rotated and graded lattices are treated separately \citep{Jadidi2026}.

For the design of porous components, the principal choice lies between the two kinds of network. In a tortuous network the dissipation is distributed over the pore space and the drag varies smoothly with the flow rate. In a pore--throat network, the dissipation is concentrated near the throats and the drag depends on whether the jets remain steady.

\begin{bmhead}[Supplementary material.]
Supplementary material is provided as an ancillary file, together with the data tables and the code. It holds the run tables, the grid and box-size checks, the creeping flow of the six networks and the comparison with classic and random media in creeping flow.
\end{bmhead}
\begin{bmhead}[Acknowledgements.]
The author acknowledges the use of resources provided by the Isambard-AI National AI Research Resource (AIRR) \citep{McIntoshSmith2024}. Isambard-AI is operated by the University of Bristol and is funded by the UK Government's Department for Business, Innovation, Science and Trade (DBIST) via UK Research and Innovation; and the Science and Technology Facilities Council [ST/AIRR/I-A-I/1023]. The author used Claude (Anthropic, Claude Opus 5 models) for writing support, literature search, figure generation and managing simulation data, and takes full responsibility for the content.
\end{bmhead}
\begin{bmhead}[Funding.]
This research received no specific grant from any funding agency, commercial or not-for-profit sectors.
\end{bmhead}
\begin{bmhead}[Declaration of interests.]
The author reports no conflict of interest.
\end{bmhead}
\begin{bmhead}[Data availability statement.]
The simulation data (4025 runs), the drag law with its creeping-flow solver and the code that generates every cell are openly available at Zenodo (\url{https://doi.org/10.5281/zenodo.25660796}), the data under the licence CC BY 4.0 and the code under the MIT licence. Of the simulation runs, 236 are also used by \citet{Jadidi2026}.
\end{bmhead}
\begin{bmhead}[Author ORCID.]
M. Jadidi, \href{https://orcid.org/0000-0001-5104-1505}{https://orcid.org/0000-0001-5104-1505}.
\end{bmhead}

\appendix
\section{Validation}\label{app:validation}

\subsection{Test cases}\label{app:valcases}
\begin{figure}
\centering
\includegraphics[width=0.78\textwidth]{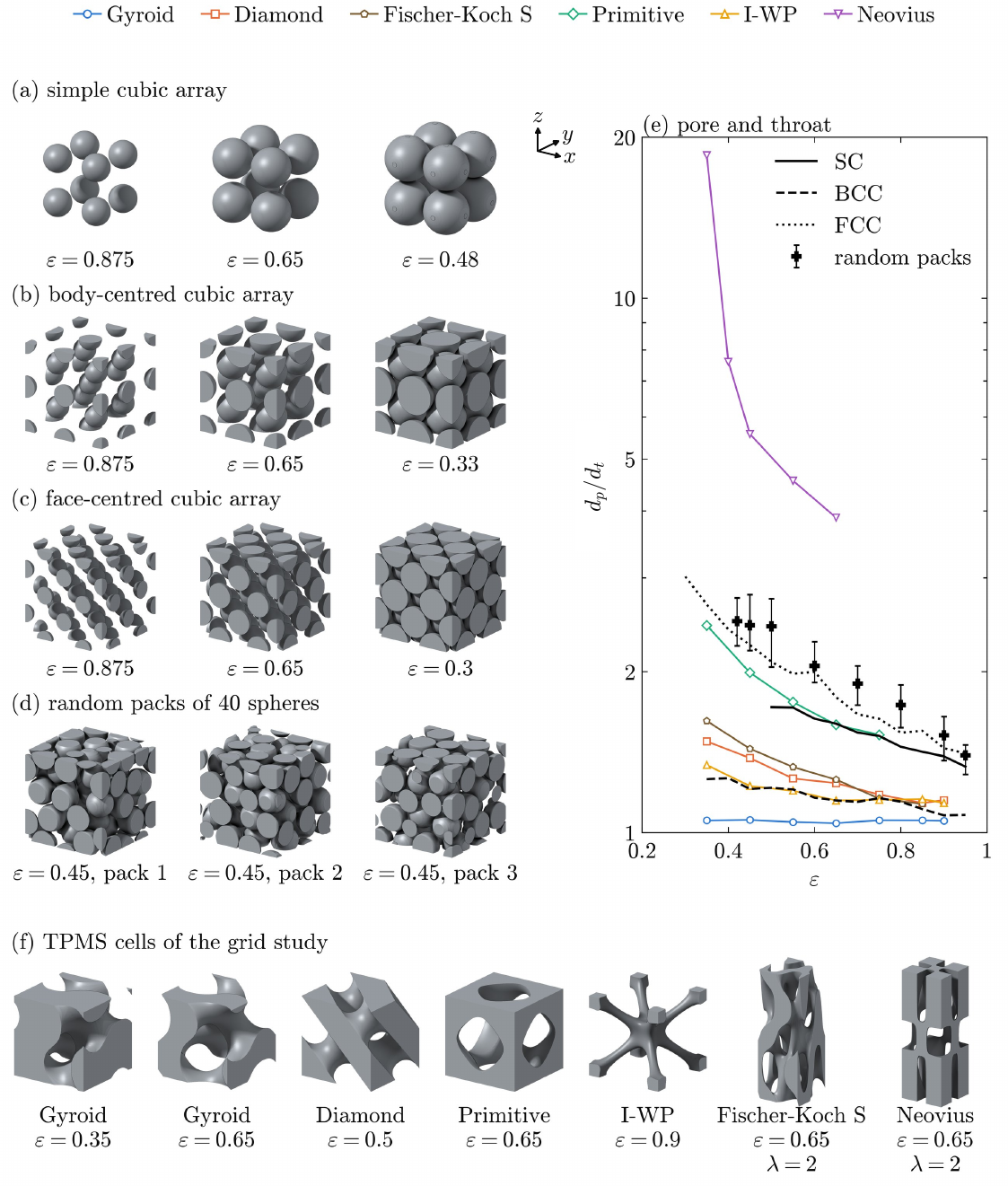}
\caption{The porous structures of the validation cases, solid shown. (a) Simple cubic (SC), (b) body-centred cubic (BCC) and (c) face-centred cubic (FCC) arrays of equal spheres, $2\times2\times2$ cells, at a dilute porosity, at $\varepsilon=0.65$ and near contact of neighbouring spheres (0.476, 0.320 and 0.260). (d) The three random packs of 40 spheres at $\varepsilon=0.45$, one periodic box each. (e) Ratio of the largest inscribed pore diameter to the throat diameter against porosity, arrays (black lines, shown above contact), random packs (mean and range of the three packs) and the six TPMS families (colours, \S\,\ref{sec:measures}). (f) The TPMS cells of the grid study (figure~\ref{fig:validation}(b)), one cell each. The axes hold for every render.}
\label{fig:valgeom}
\end{figure}

The solver is checked on four groups of porous media whose geometry spans that of the TPMS networks (figure~\ref{fig:valgeom}). The first is the simple cubic array of spheres at solid fraction 0.125, the classic test of a periodic array, whose drag is known from the series solution of \citet{Sangani1982}. Each sphere stands alone in a wide pore, and the fluid passes between the rows in open straight lanes.

The second group is the three cubic arrays of equal spheres, simple, body-centred and face-centred, at porosities from 0.30 to 0.95. Neighbouring spheres touch at porosities of 0.476, 0.320 and 0.260, below which they overlap and close the gaps between them. Above these porosities, each array is one connected pore space, with chambers between the spheres and throats at the windows between three or four neighbours (figure~\ref{fig:valgeom}(a--c)). The arrays differ in the alignment of these windows. In the simple cubic array, the windows line up along the cell axes and leave straight lanes, and at porosity 0.65 the chambers are $1.6$ times wider than the throats, as in the Primitive (figure~\ref{fig:valgeom}(e)). In the body-centred and face-centred arrays, each window faces a sphere of the next layer, which leaves less room for a straight path. At porosity 0.60, straight paths fill 57\,\% of the pore space of the simple cubic array, 30\,\% of the body-centred and 12\,\% of the face-centred one. Their chambers are 1.15 and 1.8 times wider than the throats at porosity 0.65, compared with 1.04 to 1.26 in the Gyroid, Diamond and Fischer--Koch~S.

\begin{figure}
\centering
\includegraphics[width=0.80\textwidth]{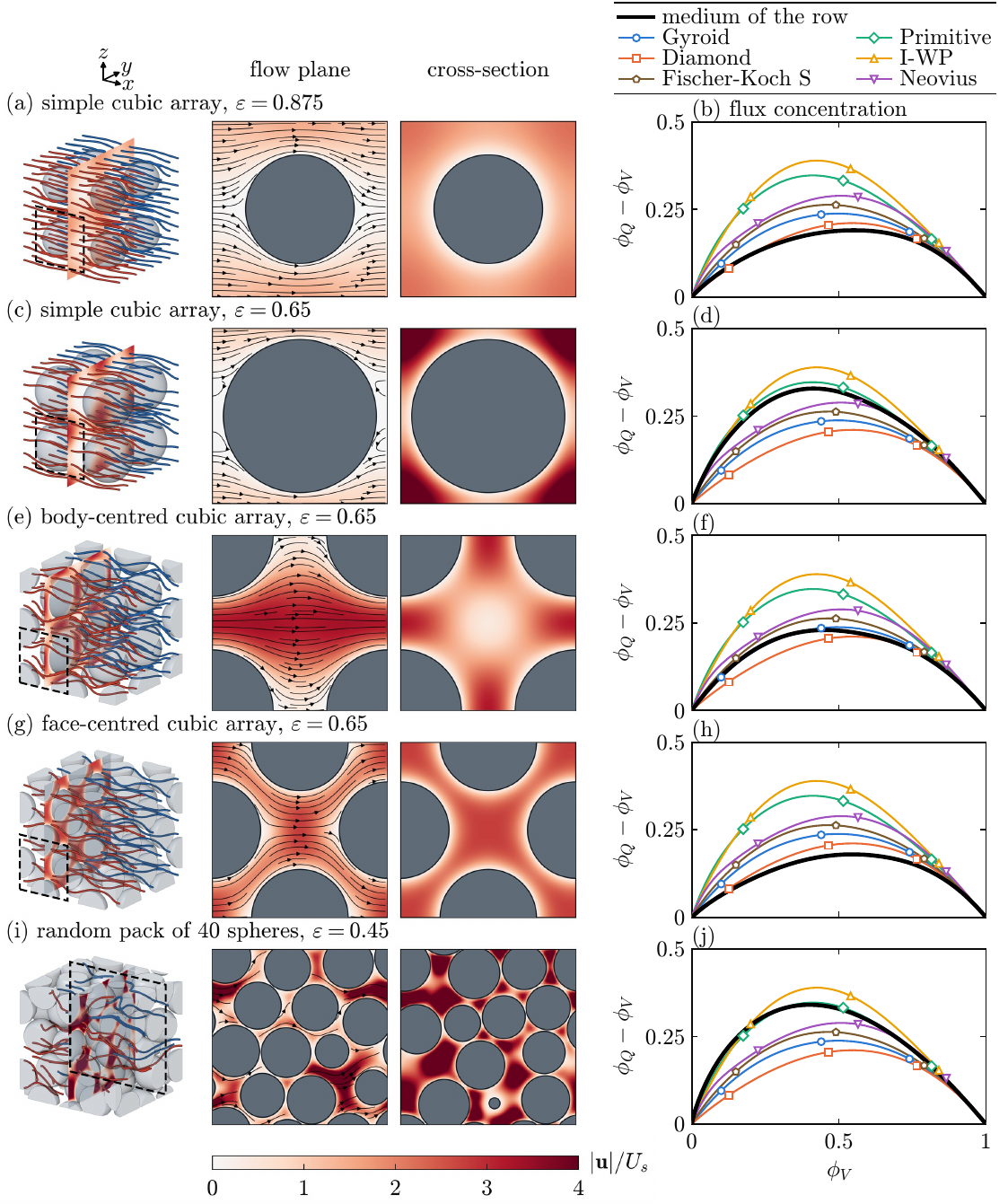}
\caption{Creeping flow through the validation media, flow from left to right along $x$. (a) Simple cubic array at $\varepsilon=0.875$, (c) simple cubic, (e) body-centred and (g) face-centred cubic arrays at $\varepsilon=0.65$, and (i) the first random pack at $\varepsilon=0.45$. Left, the periodic box ($2\times2\times2$ cells for the arrays) as glass with the narrowest cross-section coloured by the speed $|\mathbf{u}|/U_s$ and paths dyed red and blue from the two halves of the inlet; middle, the speed on the flow plane through the sphere centres with streamlines, $x$ to the right and $z$ upwards; right, the speed on the narrowest cross-section, $y$ to the right and $z$ upwards. The dashed outline marks the flow plane in the periodic box. The colour scale saturates in the lanes of the simple cubic array at $\varepsilon=0.65$ (largest speed $5.3\,U_s$) and in the throats of the random pack ($15\,U_s$). (b,d,f,h,j) Flux concentration, the fraction of the flux $\phi_Q$ carried by the fastest fraction $\phi_V$ of the fluid volume, shown as its excess $\phi_Q-\phi_V$ over uniform flow, for the medium of the row (thick black line) and the six TPMS families at $\varepsilon=0.65$ (coloured lines with symbols).}
\label{fig:valflow}
\end{figure}

The third group is three random packs of 40 equal spheres in a periodic box, made by shrinking the spheres of a pack that touches at porosity 0.40 to solid fractions from 0.20 to 0.62. They have neither lanes nor a repeated chamber. Their spread of pore sizes is the widest among the arrays and packs, with chambers 2.8 times wider than the throats at porosity 0.45 (figure~\ref{fig:valgeom}(d,e)), and only the Neovius, whose necks close near percolation, has a larger contrast. The fourth group is the five TPMS cells of the grid study, chosen for the narrowest throats and thinnest walls of the data set. They are the Gyroid at porosities of 0.35 and 0.65, the Diamond at 0.50, the Primitive at 0.65 and the I-WP at 0.90. The Fischer--Koch~S and Neovius at porosity 0.65, stretched to $\lambda=2$, are added (figure~\ref{fig:valgeom}(f)). The creeping flow through the sphere arrays and one of the packs is shown in figure~\ref{fig:valflow}.

\par\vskip0pt plus7\baselineskip\penalty-250\vskip0pt plus-7\baselineskip
\subsection{Flow in the test cases}\label{app:valflow}
The creeping flow through these media takes the same two forms as in the TPMS of \S\,{S4.2.1} (figure~\ref{fig:valflow}). Around the isolated spheres of the dilute simple cubic array, the dyed paths bend only gently, and the hydraulic tortuosity is 1.01 (figure~\ref{fig:valflow}(a)). As the spheres grow, straight lanes develop along the cell edges, at the corners of the cross-section, and bypass the narrow gaps between the spheres (figure~\ref{fig:valflow}(c)). The flow in the lanes reaches $5.3\,U_s$, while the gaps carry almost no flow, and the paths remain straight, with a tortuosity of 1.02, as in the Primitive.

In the body-centred and face-centred arrays, these lanes are much narrower because each window faces a sphere of the next layer, and the dyed paths weave around the spheres (figure~\ref{fig:valflow}(e,g)). The flow is distributed more evenly over the pore space, its peak falls to $3.3$ and $2.8\,U_s$, and the tortuosity rises to 1.07 and 1.12, close to that of the Gyroid and Diamond. The random pack combines both features. Its paths wind, with a tortuosity of 1.23, and its narrowest throats carry jets of up to $15\,U_s$ (figure~\ref{fig:valflow}(i)).

The uniformity of the flow is measured by the flux fraction $\phi_Q$ carried by the fastest volume fraction $\phi_V$ of the fluid (figure~\ref{fig:valflow}(b,d,f,h,j)). In the simple cubic array at porosity 0.65, half of the flux passes through 23\,\% of the fluid, close to the values of 22 and 21\,\% in the Primitive and I-WP. The body-centred and face-centred arrays need 29 and 35\,\%, similar to the Gyroid and Diamond (30 and 33\,\%). The random pack is the most uneven, with half of the flux in 21\,\% of the fluid at a lower porosity. The test cases thus include the straight lanes of the pore--throat networks, the tortuous paths of the Gyroid group and the uneven throats of a disordered medium.

\subsection{Summary of the checks}\label{app:valsummary}
Table~\ref{tab:validation} lists the validation cases, which cover porosities from 0.30 to 0.95, cells with one to 40 solid bodies, straight lanes, tortuous paths, and the thin walls and narrow throats of the TPMS. The references are an exact series solution, tabulated boundary-integral results, the lattice-Boltzmann fits of \citet{HillKochLadd2001b}, the permeabilities of \citet{Rusnak2026}, and the grid limit of the solver itself.

\begin{table}
\centering
\caption{The validation cases, with the number of lattice nodes per sphere radius $a/\Delta x$ or per cell length $N$, the reference and the largest difference from it unless stated.}
\label{tab:validation}
\begin{tabular}{@{}llll@{}}
\toprule
Case & Porosity & Resolution & Result \\
\midrule
Simple cubic array & 0.875 & $a/\Delta x=$ 5.0--9.9 & drag $-0.19\,\%$ at $a/\Delta x=7.4$, \citet{Sangani1982} \\
SC, BCC, FCC arrays & 0.30--0.95 & $N=96$ & $K$ 4.1\,\%, median 1.7\,\%, \citet{ZickHomsy1982} \\
Random packs (3) & 0.38--0.80 & $N=128$ & $F_0$ $-8.5$ to $+26\,\%$, \citet{HillKochLadd2001b} \\
TPMS cells (7) & 0.35--0.90 & $N=$ 32--160 & $K$ 0.7\,\% at $N=96$, grid limit $K_\infty$ \\
TPMS cells (4) & 0.74--0.90 & $N=96$, 128 & $K$ $+2.4\,\%$, \citet{Rusnak2026} \\
\bottomrule
\end{tabular}
\end{table}

\subsection{Validation results}\label{app:valresults}
\begin{figure}
\centering
\includegraphics[width=\textwidth]{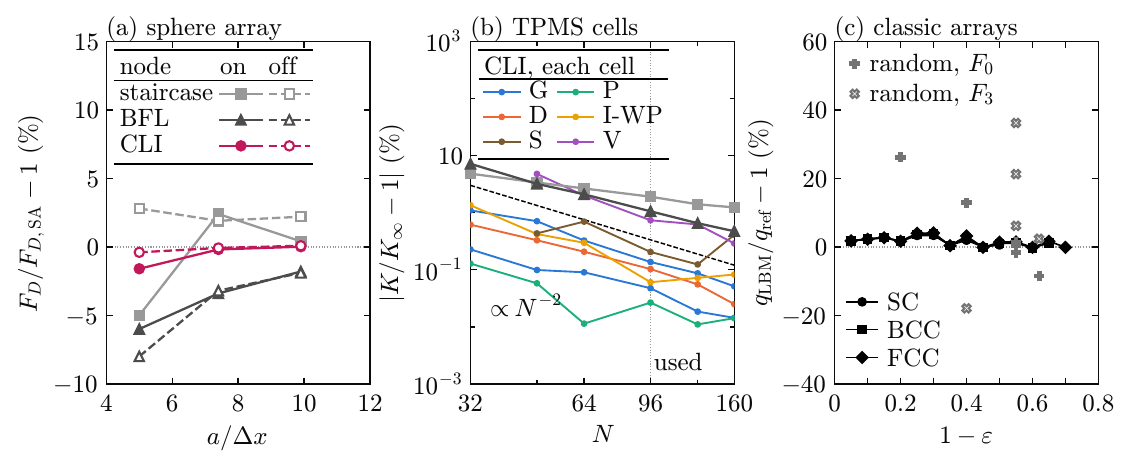}
\caption{Validation of the wall treatment. (a) Drag $F_D$ on a simple cubic array of spheres at solid fraction 0.125 relative to the series solution $F_{D,\mathrm{SA}}$ of \citet{Sangani1982}, against the sphere radius in lattice spacings, for staircase bounce-back, the interpolation of \citet{Bouzidi2001} (BFL) and the central linear interpolation of \citet{Ginzburg2008} (CLI), with the sphere centred on a node (solid lines) and off the nodes (dashed lines). (b) Permeability error against the number of nodes per cell length $N$, relative to the limit $K_\infty$ extrapolated from CLI at $N\geqslant 64$. Staircase and BFL walls, in the symbols of (a), show the largest error over five cells (Gyroid at porosity 0.35 and 0.65, Diamond 0.50, Primitive 0.65, I-WP 0.90). CLI is shown for each cell as a line in its family colour (S, Fischer--Koch~S; V, Neovius), with the Fischer--Koch~S and Neovius at porosity 0.65 stretched to $\lambda=2$. The dashed line has slope $N^{-2}$ and the dotted line marks the resolution used, $N=96$. (c) Classic arrays relative to published values $q_\mathrm{ref}$, the permeability of the simple cubic, body-centred and face-centred sphere arrays against \citet{ZickHomsy1982} and, for three random packs of 40 spheres, the Stokes drag $F_0$ against table~1 and the inertial slope $F_3$ against equation~(7) of \citet{HillKochLadd2001b}.}%
\label{fig:validation}
\end{figure}

The wall treatment is tested first on the isolated spheres of the simple cubic array (figure~\ref{fig:validation}(a)). With 7.4 lattice nodes per sphere radius, central linear interpolation \citep{Ginzburg2008} reproduces the drag of \citet{Sangani1982} with a difference of $-0.19\,\%$ when the sphere is centred on a node and $-0.08\,\%$ when it is centred between nodes. The corresponding differences are $+2.4\,\%$ and $+1.9\,\%$ for staircase walls, and $-3.4\,\%$ and $-3.2\,\%$ for the interpolation of \citet{Bouzidi2001}. Only the central scheme gives nearly the same drag for both positions of the sphere on the lattice.

The same ranking is found on the TPMS cells (figure~\ref{fig:validation}(b), table~S2 of the supplementary material). With central interpolation, the error of the permeability falls about as $N^{-2}$. At the production resolution $N=96$, it is at most $0.14\,\%$ in the five unstretched cells and $0.7\,\%$ in the stretched Neovius, whose narrow necks converge last. Staircase walls converge slowly and still give an error of $1.9\,\%$. The thinnest walls, at porosity 0.90, are about ten nodes thick at this resolution. An independent check is available for three of the networks. \citet{Rusnak2026} computed the permeability of two Gyroids, a Diamond and a Fischer--Koch~S at porosities of 0.744, 0.901, 0.81 and 0.855 with another lattice-Boltzmann code on 200 nodes per cell length. The present values, carried to these porosities with the finite-difference solver of \S\,\ref{sec:onset}, are 1.5 to 2.4\,\% higher. The value for the Fischer--Koch~S is less certain, because its porosity is given as 0.855 with the permeability and as 0.87 in their list of geometries.

The connected pore spaces of the sphere arrays and packs test the solver where throats and lanes shape the flow, as in the TPMS (figure~\ref{fig:validation}(c)). Over porosities from 0.30 to 0.95, the permeability of the three cubic arrays lies within 4\,\% of the values of \citet{ZickHomsy1982}, with a median difference of 1.7\,\%. The error does not grow as the spheres approach contact and the throats close. For the random packs, the Stokes drag lies within 9\,\% of \citet{HillKochLadd2001b} at solid fractions of 0.55 and above, and is 13\,\% and 26\,\% higher at 0.40 and 0.20. A likely reason is that the packs made here by shrinking a dense pack retain its even spacing, which the equilibrium arrangements of \citeauthor{HillKochLadd2001b} lack at low solid fraction. Evenly spaced spheres resist the flow more, as the ordered arrays do. The inertial slope is fitted over only two to four runs, and it lies within a factor of 0.82 to 1.36 of their correlation for the inertial drag.
\section{Uncertain inertial runs}\label{app:uncertain}

A small part of the inertial runs is less certain than the rest, either because the grid is coarse for the narrowest passages or because the peak velocity approaches the limit of the method. Many of these runs were repeated on finer grids, and the repeats replace the first results. The 95 of the 2266 runs that remain uncertain are marked in figure~\ref{fig:inertia} and left out of the fit and the tests of the two-number drag law (\S\,\ref{sec:twonumber}). Section~S2 of the supplementary material describes all repeats.

In the tightest cells near $Re_L=300$, 76 runs that had remained stable only with the subgrid-scale model were repeated on 128 nodes per cell. In five families, the inertial part of the drag changed by 4\,\% in the median. In the I-WP, the first grid of 64 nodes per cell overpredicts the drag of the tightest cells, and the inertial part is 7 to 48\,\% lower on the finer grid. The I-WP runs of this kind that were not repeated have an uncertainty of about 35\,\% in $F$, and that of the randomly chosen cells below porosity 0.40 is 10 to 15\,\% in the pressure drop. In the fastest runs, at $Re_L\approx2000$, repeats on 224 nodes per cell changed the inertial part by between $-14$ and $+9\,\%$. The averaging time matters less. In 87\,\% of the unsteady runs without a drift, the averages over the last $10^4$ and $10^5$ steps agree within 2\,\% in $F$, and the 32 runs that still drift are marked in the supplementary data.   %

\bibliographystyle{jfm}
\bibliography{references}
\end{document}